\documentclass[twocolumn,trackchanges,twocolappendix]{aastex701}

\usepackage{comment}
\usepackage{subcaption}
\usepackage{amsmath}
\usepackage{float}
\usepackage{caption}
\usepackage{enumitem}
\usepackage{balance}
\usepackage{booktabs}
\usepackage{xcolor}
\usepackage{colortbl}
\usepackage{array}
\usepackage[most]{tcolorbox}
\usepackage{soul}
\setul{}{0.8pt}
\usepackage{orcidlink}

\definecolor{deepgreen}{RGB}{0, 128, 0}
\definecolor{deepyellow}{RGB}{204, 153, 0}

\newif\ifhighlight
\newif\ifshowdel

\highlightfalse \showdelfalse

\newcommand{\new}[1]{{\ifhighlight\bfseries\color{deepgreen}\fi #1}}
\newcommand{\del}[1]{\ifshowdel{\setstcolor{red}\st{#1}}\else\unskip\fi}

\makeatletter
\long\def\myfntext#1{%
  \noindent\rule{\columnwidth}{0.4pt}\par\vspace{1pt}%
  \parindent 1em\noindent\hb@xt@1.8em{\hss\@makefnmark}#1}
\AtBeginDocument{%
  \setlength{\skip\footins}{14pt} 
  \setlength{\footnotesep}{10pt}%
  \def\footnoterule{}%
  \let\@makefntext\myfntext
}
\makeatother

\begin{document}


\title{\Large 
Investigating the dark matter halo--stellar disk shape correlation and its dependence on galaxy properties and environments using TNG50}


\author[orcid=0009-0000-9770-3957,gname=Protap, sname=Halder]{Protap Halder}
\affiliation{Joint Astronomy Programme, Department of Physics, Indian Institute of Science, Bangalore 560012, India; \href{mailto:protaphalder@iisc.ac.in}{protaphalder@iisc.ac.in}}
\affiliation{Indian Institute of Astrophysics, Koramangala, Bangalore 560034, India}
\email{protaphalder@iisc.ac.in} 

\author[orcid=0000-0001-8996-6474, gname=Mousumi,
sname= Das]{Mousumi Das}
\affiliation{Indian Institute of Astrophysics, Koramangala, Bangalore 560034, India}
\email{mousumi@iiap.res.in}

\author[orcid=0000-0002-3353-6421,gname=Sioree, 
sname= Ansar]{Sioree Ansar} 
\affiliation{Institute for Computational Cosmology, Department of Physics, Durham University, South Road, Durham DH1 3LE, UK}
\affiliation{Centre for Extragalactic Astronomy, Department of Physics, Durham University, South Road, Durham DH1 3LE, UK}
\email{sioreeansar@gmail.com}

\author[orcid=0000-0002-7771-180X, gname= Subinoy, sname= Das]{Subinoy Das}
\affiliation{Indian Institute of Astrophysics, Koramangala, Bangalore 560034, India}
\email{subinoy@iiap.res.in}

\author[orcid=0000-0002-2791-5011, gname=Razieh, sname=Emami]{Razieh Emami}
\affiliation{School of Astronomy, Institute for Research in Fundamental Sciences (IPM) P. O. Box 19395-5746, Tehran, Iran} \email{r.meibody@gmail.com}

\begin{abstract}

We investigate the connection between dark matter halo shape and stellar disk shape for $1{,}614$ disk galaxies ($1{,}186$ isolated, $428$ merging or/and tidally interacting) at redshift $z=0$, using the cosmological magnetohydrodynamical TNG50 simulation. We estimate halo--disk shapes using the Enclosed Volume Iterative Method via the shape parameters: minor-to-major axis ratio ($s$), intermediate-to-major axis ratio ($q$) and triaxiality ($T$). Our analysis shows that all disk--halo shape parameters are positively correlated within the stellar half-mass radius ($\mathrm{r<r^{\star}_{1/2}}$). Massive galaxies ($\mathrm{\log(M_\star/M_\odot) \geq 10}$) show a stronger shape correlation ($\rho_s(T) = 0.82$) than lower-mass galaxies ($\rho_s(T) \approx 0.16$--$0.30$), while gas-rich galaxies (gas fraction, $\mathrm{f_{gas} \geq 0.75}$) show the weakest correlations in $q$ and $T$ -- an opposite trend reflecting the $M_\star - f_{gas}$ anticorrelation. Environmental disturbances (mergers, tidal interactions) do not significantly affect $q$ and $T$ correlations within $\mathrm{r<r^{\star}_{1/2}}$, although $s$ correlation is weaker for merger-affected galaxies. All correlations decline gradually with increasing galaxy radius. The minor axes of the shape ellipsoids of the stellar disk and DM halo are well aligned and not significantly affected by environments. The angular momenta of both components are also well aligned for most galaxies within $r<2\,r^{\star}_{1/2}$; as this alignment increases, $q$ and $T$ correlations become stronger. Our results indicate that halo shape ($q$, $T$) closely follows stellar disk shape in the inner disks of massive galaxies, with this coupling weakening for lower-mass systems; environmental perturbations have little effect on triaxiality and alignment, although flattening ($s$) shows a weakly reversed trend across $M_\star$, $f_{gas}$ and environment. 

\end{abstract}


\keywords{\uat{Galaxies}{573} --- 
\uat{Cosmology}{343} --- 
\uat{Hydrodynamical simulations}{767} --- 
\uat{Galaxy dark matter halos}{1880} ---
\uat{Disk galaxies}{391} ---
\uat{Galactic structure}{622}\\[6pt]}

\section{Introduction} \label{sec:Introduction}

Probing the dark matter (DM) halo shape of a galaxy is observationally challenging\new{, because the halo can be traced only through its gravitational effects on visible matter and light. Consequently, many of the currently available methods directly depend on the shape and orientation of the visible part of the galaxy. Weak galaxy-galaxy gravitational lensing, in which lens galaxies are stacked after aligning them along the major axes of their light distributions, provided the first detection of halo flattening on galaxy scales~\citep{2004ApJ...606...67H}. A subsequent analysis of SDSS data, however, found no significant signal~\citep{2006MNRAS.370.1008M}, whereas a recent analysis by \citet{2021A&A...646A..73S} combined five weak-lensing surveys and reported a significant ($3.8\sigma$) detection of halo flattening for red lens galaxies. Because this stacking assumes that the light traces the halo orientation, any galaxy-halo misalignment dilutes the signal~\citep{2012MNRAS.420.3303B}, and recovering unbiased halo elongations from stacked lensing requires careful modeling of systematic effects~\citep{2022MNRAS.517.4827G}. 

Stellar streams, in contrast, constrain the halos of individual galaxies. In the Milky Way (MW), streams such as Sagittarius and GD-1 constrain the halo shape and its tilt relative to the stellar disk~\citep{2010ApJ...714..229L, 2025ApJ...985L..22N}. Beyond the Local Group, the curvature of projected stream tracks constrains the halo flattening relative to the host disk from imaging alone~\citep{2023ApJ...954..195N, 2026ApJ..1010..120W}; this approach has already been applied to \textit{Euclid} imaging, and upcoming data releases will extend it to large samples \citep{2026arXiv260621774E}. Other probes, such as the flaring of gaseous disks, use the baryonic components directly ~\citep{2000MNRAS.311..361O}. Interpreting these measurements in terms of the nature of DM increasingly relies on dedicated models of halo shapes~\citep{2026PhRvD.114b3049B}.

On the theoretical side, the relative shapes, orientations and angular momenta of DM and baryons in galaxy formation simulations have been studied over the past few decades. Early cosmological hydrodynamical simulations of disk galaxy formation showed that the minor axis of the inner halo, within $\sim 0.1 r_{\rm vir}$, is aligned with the stellar disk axis, whereas the orientation of the outer halo is unaffected by the presence of the disk~\citep{2005ApJ...627L..17B}. The condensation process of baryons also spins up the inner DM halo and improves the alignment between the angular momenta of the DM halo and central galaxy, although a broad misalignment persists, with a median angle of $\sim 30^{\circ}$~\citep{2010MNRAS.404.1137B}. 

Controlled N-body simulations demonstrated that the degree to which a growing disk makes the halo more spherical depends weakly on the timescales of the disk assembly, but noticeably on the orientation of the disk relative to the halo principal axes and sensitively on the gravitational importance of the disk~\citep{2010ApJ...720L..62K}. Large-volume, high-resolution cosmological hydrodynamical simulations showed that the DM distribution is generally rounder than the stellar one on galactic scales; for less massive galaxies, both components are rounder and the misalignment between them is larger than in massive galaxies and, at fixed mass, this misalignment is larger for central than for satellite galaxies~\citep{2014MNRAS.441..470T}. More recently, zoom-in simulations of MW-mass galaxies found that the inner halo shape correlates with the presence of an extended stellar disk~\citep{2019MNRAS.490.4877P}, while beyond $\sim 30$ kpc the halo minor axis can deviate from the disk axis by more than $20^\circ$, depending on the formation history of the halo and on interactions with massive satellites~\citep{2023ApJ...958...44B}. These qualitative conclusions have remained consistent across several cosmological simulations. Modern cosmological simulations allow these trends to be examined in large, statistical samples of galaxies.} \del{and there are only a few indirect inferences of the halo shapes of nearby galaxies, including our own Milky Way(MW)}\ 

Cosmological simulations are useful for investigating DM halo shapes in detail and exploring their connection to the stellar and gas disks of galaxies because they produce populations of galaxies that follow several fundamental relations found in observations, such as the (baryonic) Tully-Fisher relation \citep{2025A&A...696A..52B}, the stellar mass–size relation \citep{2022MNRAS.509.2654V}, the star-forming main sequence \citep{2019MNRAS.485.4817D}, and the galaxy mass–metallicity relation \citep{2019MNRAS.484.5587T}. That simulated galaxy populations reproduce these relations independently gives confidence that simulations are a reliable method for studying an unobserved quantity such as dark matter in connection with the visible baryonic component.

\new{Building on this earlier work, recent studies} \del{Previous studies in the literature} have used the Illustris and the IllustrisTNG simulations to analyze the DM halo shapes of MW-like galaxies. They showed how shape parameters correlate with the baryonic properties of the disks \citep{2019MNRAS.484..476C}, and how different types of stretching and twisting occur in the halo \citep{emami.etal.2021}. Other studies have examined the statistical variation of DM halo shapes with the shape of baryonic matter using different cosmological galaxy simulations such as the Magneticum simulation~\citep{2016MNRAS.463.1797D,Valenzuela2024}. These studies focused on galaxies of all morphological types with stellar mass $M_\star \geq 2 \times 10^{10} M_\odot$ and found that the DM halo follows the stellar disk shape in the inner disk, but the halo is systematically more spherical than its stellar counterpart, with high-mass galaxies showing significant triaxiality in both components. 

In a complementary study, \citet{Keith2025} used $80$ central and satellite dwarf galaxies drawn from three simulation suites -- the ``Marvelous Massive Dwarfs,'' ``Marvelous Dwarfs,'' and ``DC Justice League'' suites -- spanning stellar masses of $10^{6}$--$10^{10}\,M_\odot$, and found that stellar shapes reliably trace the DM shapes, a tendency that is particularly strong in non-disky systems. Disky dwarf \del{galaxy} \new{galaxies}, however, \del{has} \new{have} more spherical and less oblate DM \del{halo} \new{halos} than their stellar \del{component} \new{components}, with the minor axes showing the strongest alignment between the two. Together, these studies indicate that the DM halo is consistently rounder than the baryonic disk it hosts, with the two components remaining geometrically coupled \citep{Valenzuela2024, Keith2025}.

The following general picture is now well established: dark matter halos, which are triaxial and elongated when evolved without baryons \citep{1991ApJ...378..496D}, become progressively rounder in their inner regions as baryonic condensation redistributes mass through gravitational torques \citep{1991ApJ...377..365K, 1994ApJ...431..617D, 2004ApJ...611L..73K, 2010ApJ...720L..62K}, producing a tighter coupling between the halo and disk shapes\new{~\citep{2005ApJ...627L..17B,2010MNRAS.404.1137B,2014MNRAS.441..470T}}. However, the dependence of the stellar disk--halo shape coupling (correlation) on galaxy properties such as stellar mass, gas mass fraction, galactic radius, environment, and disk--halo angular momentum alignment has not been systematically explored. \citet{2019MNRAS.484..476C} examined how the DM halo shape correlates with baryonic properties using Illustris and IllustrisTNG, but did not consider environmental effects or restrict the sample to rotationally supported disk galaxies; \citet{Valenzuela2024} examined the stellar disk--halo shape correlation using the Magneticum simulation, but for a mixed sample of disky and non-disky morphological types, and did not explore its dependence on gas content or environment; \citet{Keith2025} examined the disk--halo shape connection for galaxies with stellar mass $M_\star < 10^{10} M_\odot$ and therefore did not cover massive galaxies with stellar mass, $M_\star \geq 10^{10} M_\odot$. 

\new{Quantifying these dependencies is also relevant for observations, since weak-lensing stacking and stream-based analyses either assume or test a particular alignment between the visible galaxy and its halo~\citep{2012MNRAS.420.3303B,2023ApJ...954..195N, 2026ApJ..1010..120W}. The interpretation of such measurements therefore depends significantly on the predicted strength and scatter of this alignment and on how it varies across galaxy types.} 

Here, we address these gaps using a large statistical sample of rotationally supported galaxies from the $TNG50$ simulation at redshift $z = 0$ \citep{ 2019ComAC...6....2N,2019MNRAS.490.3196P,2019MNRAS.490.3234N}. \new{$TNG50$’s combination of resolution and large volume allows us to extend the picture established by earlier studies, into a systematic quantitative analysis.}\del{First, unlike \citet{Valenzuela2024}, who included both disky and non-disky morphologies, we restrict our sample to rotationally supported disk galaxies alone, isolating a population for which the disk--halo geometric coupling is most directly meaningful. Second,} We examine how disk--halo shape correlations depend on stellar mass, gas mass fraction, galaxy environment, and galactocentric radius within a single, self-consistent sample. \del{, rather than treating them separately as in previous studies.} We also examine how the geometric alignment between the minor axes of the stellar disk and dark matter halo shape ellipsoids depends simultaneously on stellar mass and environment. Finally, we investigate how the alignment between their angular momentum vectors relates to the strength of the disk--halo shape correlations, providing new insight into the coupling between the shapes of baryons and dark matter.

The paper is organized as follows. We briefly introduce the $TNG50$ simulation and sample selection in Section~\ref{sec:TNG50 simulation and Sample selection}. We explain the methodology in Section~\ref{sec:Methodology}. Then, in Section~\ref{sec:Results}, we present the results of our main analysis. We summarize and discuss our results in Section~\ref{sec:Summary and Discussion}, and finally present the conclusions in Section~\ref{sec:Conclusions}.
\\[2pt]

\begin{figure*}
    \centering
    \includegraphics[width=1\linewidth]{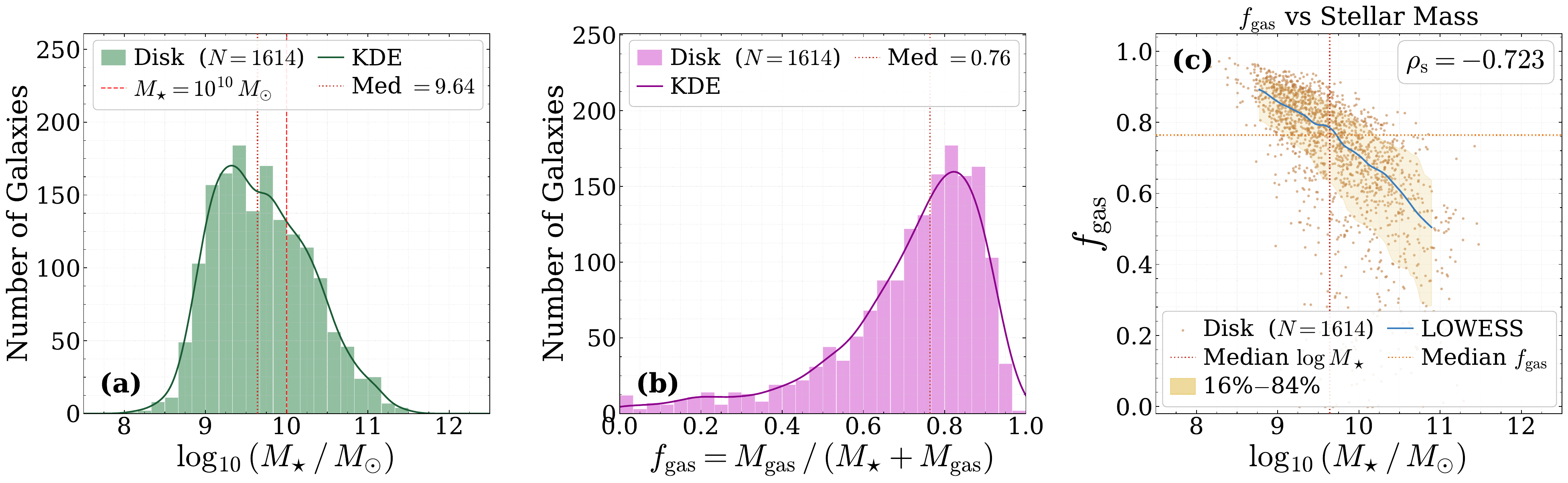}
    \caption{Distributions of the stellar mass ($M_\star$) (panel~a), gas mass fraction $f_{\rm gas} = M_{\rm gas}/(M_\star + M_{\rm gas})$ (panel~b), and $f_{\rm gas}$ vs $M_\star$ (panel~c) for the disk galaxy sample (N=1614) at redshift $z = 0$ ($TNG50$, snapshot~99, circularity fraction $> 40\%$). The solid curves in panels (a) and (b) show the Kernel Density Estimate (KDE); faint dotted vertical lines mark the median of each distribution (${\mathrm\log(M_\star/M_\odot) = 9.64}$ in panel~(a) and $f_{\rm gas} = 0.76$ in panel~(b)); the red dashed line in panel~(a) marks $M_\star = 10^{10}\,M_\odot$. In panel~(c) the solid blue curve is the Locally Weighted Scatterplot Smoothing (LOWESS) median, the shaded band encloses the rolling 16th--84th percentile range, and $\rho_{\rm s}$ is the Spearman rank coefficient between $f_{\rm gas}$ and $M_\star$. \\}
    \label{fig:Hist of stellar mass and gas mass fraction}
\end{figure*}

\section{TNG50 simulation and Sample selection} \label{sec:TNG50 simulation and Sample selection}

We used data from the TNG$50$ simulation, a high-resolution cosmological gravo-magnetohydrodynamical galaxy simulation and part of the IllustrisTNG suite\footnote{\url{https://www.tng-project.org}} \citep{ 2019ComAC...6....2N, 2019MNRAS.490.3196P,2019MNRAS.490.3234N}. It evolves dark matter, cosmic gas, luminous stars, and supermassive black holes from a starting redshift of $z=127$ to the present day ($z = 0$) using the moving mesh code AREPO~\citep{2010MNRAS.401..791S}, and produces $\sim$ $8{,}000$ well-resolved galaxies at redshift $z = 0$. Its  average mass resolution is $8.5 \times 10^4 \ M_\odot$ for baryonic particles and $4.5 \times 10^5 \ M_\odot$ for dark matter particles.

We selected our galaxy sample in two stages. In the first stage, we built a full sample of $1{,}614$ galaxies by applying cuts on the circularity fraction and on a minimum dark-matter-to-stellar mass ratio. This galaxy sample is used to study the shape correlation between the stellar disk and the dark matter halo. In the second stage, we subdivided this sample by two important galaxy properties, stellar mass and gas mass fraction, and by environment. The galaxies are classified into merger, tidal and secular categories to examine how the shape correlations depend on galaxy \del{properties and} environments.

\del{We first start with a large sample of $7{,}904$ well-resolved  galaxies from the $TNG50$ at redshift z=0.} \new{We select the $7{,}904$ galaxies at redshift $z=0$ in the TNG50-1 supplementary stellar circularities catalog of \citet{2015ApJ...804L..40G}, publicly released with the $TNG50$ data \citep{2019ComAC...6....2N}. This catalog includes all galaxies with stellar mass $M_\star \geq 10^{8}\,{\rm M_\odot}$ within twice the stellar half-mass radius ($2\,r^{\star}_{\mathrm{1/2}}$). All galaxies in this sample are kinematically resolved with a minimum of $1{,}545$ star particles, which is above the threshold of $1{,}000$ stellar particles adopted in \citet{2022MNRAS.515.1524Z}. These galaxies are therefore well resolved for studying their kinematics and morphology.} 

To build our galaxy sample of rotationally supported (disk) galaxies, we use the following selection procedure. The circularity parameter ($\epsilon_{i}$) is widely used to quantify the diskiness of a galaxy \citep{2003ApJ...597...21A}. The circularity parameter, defined in Appendix~\ref{app:Definition of Circularity Parameter}, measures how well the orbit of a particle aligns with the stellar disk plane. For each galaxy, we divide the stellar particles into two groups according to whether $\epsilon_{i}$ is greater or less than $0.7$. The fraction of particles whose $\epsilon_{i}$ is greater than $0.7$ is known as the circularity fraction ($f_{\epsilon}$). Galaxies with  $f_{\epsilon}>40\%$ (i.e., in which more than $40\%$ of stellar particles have $\epsilon_{i}>0.7$) are generally considered disk galaxies. In our case, we obtain $1{,}616$ galaxies that satisfy this condition. This is our initial disk galaxy sample at redshift $z = 0$ from the TNG$50$ simulation.

We found that two galaxies in this sample have dark matter masses below $1\%$ of their stellar masses. They are poorly suited candidates for calculating the shape of the dark matter halo. For these, the shape calculation is either impossible or not meaningful, especially near stellar half-mass radius owing to the very small number of DM particles. We therefore removed these two galaxies.

After these two cuts, our final sample contains $1{,}614$ disk galaxies at $z= 0$ ($1{,}284$ centrals and $330$ satellites), which we use for all subsequent analysis.


To explore how the halo and disk shapes, and the connection between them, depend on galaxy properties and environment, we divide our disk galaxy sample into a few categories based on these properties and environments. We consider two important properties: the total stellar mass and the gas-to-baryon mass ratio. 

In Figure~(\ref{fig:Hist of stellar mass and gas mass fraction}), we show the distribution of stellar mass ($M_\star$), gas-to-baryon mass ratio ($f_{gas}$) and the correlation between them for our full sample of $1,614$ galaxies. Figure~\ref{fig:Hist of stellar mass and gas mass fraction}(a) shows the histogram of the stellar mass ($M_\star$) of this galaxy sample. Here, the total stellar mass ranges from ${10^{8.5}}$ to ${10^{11.3}}$ $M_\odot$, which means that our sample covers a large part of the $TNG50$ stellar mass range and is therefore well suited for statistical analysis. We divide the full sample into three stellar mass bins of $\log(M_\star/M_\odot) < 9$, $9$--$10$, $\geq 10$, and these bins contain 174, 948, and 492 galaxies, respectively. 

The second important quantity for our analysis is the gas-to-baryon mass ratio,
$f_{\rm gas} = M_{\rm gas}/(M_\star + M_{\rm gas})$, which we call the gas mass fraction. Figure~\ref{fig:Hist of stellar mass and gas mass fraction}(b) shows the histogram of $f_{\rm gas}$, which also spans a wide range of gas mass fractions. Based on $f_{\rm gas}$, we divide the full disk sample into three categories of gas-poor, moderately gas-rich, and gas-rich galaxies. We define gas-poor galaxies as $f_{gas} < 0.5$, moderately gas-rich as  $0.5 \leq f_{gas} <0.75 $, and gas-rich as $ f_{\rm gas} \geq 0.75$. A value of $f_{\rm gas}=0.5$ corresponds to equal gas and stellar mass in a galaxy. \del{We divide the range $0.5 \leq f_{\rm gas} \leq 1.0$ into two equal bins, with the common boundary of bins at $f_{\rm gas}=0.75$. At this value, the gas-to-stellar mass ratio is $M_{\rm gas}/M_{\star} = 0.75/0.25 = 3$, i.e., the gas mass is three times the stellar mass.} We find $194$, $561$, and $859$ galaxies in these three categories, respectively. Figure~\ref{fig:Hist of stellar mass and gas mass fraction}(c) shows the variation of the gas mass fraction ($f_{\rm gas}$) with the stellar mass ($M_\star$). They are strongly anti-correlated ($\rho_{\rm s} = - 0.72$). Our sample thus follows the well-known trend that massive galaxies are generally gas-poor, whereas low-mass galaxies are gas-rich.

We also divide the sample into two categories by environment. We construct one of them with the galaxies that evolved secularly over the last $3$ Gyr, and we call this the isolated galaxy sample; and the other sample contains those that have experienced recent mergers or interactions, which we call the disturbed sample. To do so, we examine the merger history of each galaxy over the last 5 Gyr, compute its merger strength, and use it to determine whether the galaxy has evolved secularly or undergone major or intermediate mergers. We also investigate the tidal interaction with the surrounding galaxies over the last 3 Gyr and classify galaxies by the strength of the tidal perturbation. Together, the merger-affected and tidally disturbed galaxies form the disturbed sample. Finally, we obtain $1{,}186$ isolated galaxies and $428$ disturbed galaxies. In Section~\ref{subsec:Environmental disturbance}, we explain how we calculate the merger strength and the tidal strength and how we categorize the galaxies into different subdivisions based on these quantities. \\

\section{Methodology} \label{sec:Methodology}

In this section, we present the method to calculate the DM halo shapes and stellar disk shapes and their variation with radius. We describe the galaxy properties that we use to examine how they relate to the shape of the halo and the disk. Both simulations and observations indicate that the halo shape is not constant throughout the galactic volume \citep{2006MNRAS.367.1781A, 2010ApJ...714..229L,2011MNRAS.416.1377V,emami.etal.2021}. For example, different types of twisting and stretching have been observed in the shapes of DM halos in \cite{emami.etal.2021} and similar kinds of variation have also been observed in the shapes of stellar disks \citep{2021ApJ...918....7E}. Studies in the literature show that 3D ellipsoidal fitting is one of the most suitable methods to determine the shape of both the DM halo and stellar disk \citep{2019MNRAS.484..476C}. We model the shape of the DM halo and the stellar disk using the ellipsoid of inertia in the Enclosed Volume Iterative Method following \cite{emami.etal.2021}. In the following subsection, we describe in detail how we use this method to determine the shape of the halo and the disk. Toward the end of this section, we also explain how we evaluate the two important quantities (merger strength and tidal strength) 
mentioned earlier in  Section~\ref{sec:TNG50 simulation and Sample selection} to categorize galaxies by environment.

\subsection{Enclosed Volume Iterative Method} \label{subsec:EVIM}

In this method, we consider all particles inside a volume corresponding to a particular radius to infer the shape of the distribution in the region as a whole. The Enclosed Volume Iterative Method (EVIM) was presented earlier in \citet{2011ApJS..197...30Z} and \citet{emami.etal.2021}. We summarize it briefly here. We first compute the stellar half-mass radius ($r^{\star}_{\mathrm{1/2}}$), measured from the galactic center, which serves as the normalizing radius. For shape analysis, the initial radius of a galaxy is not a fixed physical distance but a multiple of $r^{\star}_{\mathrm{1/2}}$. The sphere of this radius is then iteratively deformed and tuned into the final ellipsoid. To do this, we use the reduced moment of inertia tensor, which is calculated for the distribution of particles inside the sphere. Here, instead of standard inertia, we use the reduced moment of inertia tensor as shown in Equation (\ref{eq:reduced_inertia}).

\begin{equation}
    I_{ij}(\le r_{\rm sph}) \equiv \sum_{n=1}^{N} \frac{m_n\, x_{n,i} x_{n,j}}{R_n^2(r_{\rm sph})}, \quad i,j = 1, 2, 3,
    \label{eq:reduced_inertia}
\end{equation}

Here, $m_n$ is the mass of the n-th particle,  $R_n^2(r_{\rm sph})$ is the weight defined in Equation (\ref{eq:elliptical_radius}), and $x_{n,i}$ is the i-th coordinate of position of the n-th particle with respect to the galactic center.

\begin{equation}
    R_n^2(r_{\rm sph}) = \frac{x_n^2}{a^2(r_{\rm sph})} + \frac{y_n^2}{b^2(r_{\rm sph})} + \frac{z_n^2}{c^2(r_{\rm sph})}
    \label{eq:elliptical_radius}
\end{equation}

We diagonalize $I_{ij}$ to obtain the ellipsoid of inertia, yielding the mutually orthogonal principal-axis vectors a, b and c. Additionally, we rescale the ellipsoid by dividing by $(abc)^{1/3}$ so that the enclosed volume equals that of the initial sphere.

\begin{equation}
\begin{split}
    a &= \frac{r_{\rm sph}}{(abc)^{1/3}} \sqrt{\lambda_1}, \\
    b &= \frac{r_{\rm sph}}{(abc)^{1/3}} \sqrt{\lambda_2}, \\
    c &= \frac{r_{\rm sph}}{(abc)^{1/3}} \sqrt{\lambda_3},
\end{split}
\label{eq:axis_lengths}
\end{equation}
\del{Then, the whole system is rotated to coincide the principal axes with the coordinate axes. In a similar way, the shape calculation is done repeatedly until it is converged toward a particular ellipsoid. In this way, the initial sphere with radius $r_{\rm sph}$ is deformed into an ellipsoidal shape, and from that ellipsoidal shape to the final ellipsoidal shape through a number of iterations. This method is known as Enclosed Volume Iterative Method (hereafter EVIM). In EVIM, information about the orientation of the ellipsoid is preserved while the analysis and coordinate rotation is performed. We use this method to calculate the shape of the galactic DM halo and the stellar disk. We are interested in the collective behaviors of a region as a whole rather than looking for every subtle detail. The EVIM is a well-suited method for estimating such average properties of shapes.}

\new{The system is then rotated so that its principal axes coincide with the coordinate axes, and the procedure is repeated until the shape converges, progressively deforming the initial sphere of radius $r_{\rm sph}$ into the final ellipsoid. This method is known as the Enclosed Volume Iterative Method \citep[hereafter EVIM;][]{emami.etal.2021}.}

Among the different mass moments, the second mass moment ($I_{ij}$) has some special properties that make it unique. It describes the rotational inertia, i.e., the angular response of a system under applied torque. It also produces an ellipsoid of inertia based on the mass distribution, where the magnitude of the radius vector in any direction is proportional to the amount of mass in that direction. In this way, the ellipsoid shows the angular variation of the mass distribution.

There is another method, the Local Shell Iterative Method (LSIM). LSIM measures the shape of an ellipsoid locally in the vicinity of the ellipsoidal surface. Instead of considering a full spherical or ellipsoidal volume, it considers the particles within a spherical or elliptical shell of fixed inner and outer radii to iteratively tune the ellipsoidal shape into a final ellipsoid. \citet{2021ApJ...918....7E} used inner and outer radii of $\sqrt{3/4}$ $r_{sph}$ and $r_{sph}$, respectively.

We do not use LSIM in this work. The work of \cite{2021ApJ...918....7E} suggests that LSIM is better suited for determining the shape of the stellar component, while EVIM performs better for the DM halo \citep{emami.etal.2021}. Since our primary focus is on the DM halo shape and its correlation with the stellar disk, and since we are interested in the average (rather than local) shape properties of both components and their connection, we adopt EVIM as our shape measurement method.  

\subsection{Shape Parameters: s, q and T}
\label{subsec:Definition of shape Parameters} 

An ellipsoid is defined by its three principal axes. On the basis of their relative lengths, they are identified as the minor (c), intermediate (b), and major (a) axes, respectively, in order of increasing length. 
From these we obtain three important quantities that describe different aspects of the shape. These shape quantities are the minor-to-major axis ratio (s), the intermediate-to-major axis ratio (q) and the triaxiality parameter (T). Only two of these are independent.  

\textbf{Minor-to-major axis ratio (s):} The minor-to-major axis ratio (s) is defined as the ratio of minor to major axis, i.e., c/a. 

\textbf{Intermediate-to-major axis ratio (q):} The intermediate-to-major axis ratio parameter (q) is defined as the ratio of the intermediate to the major axis, i.e., b/a. 

{\textbf{Triaxiality Parameter (T):}} The triaxiality parameter (T) is a measure of how the three axes of an ellipsoid differ from each other. If any two of them are equal or nearly equal, the ellipsoid is no longer triaxial but a biaxial (axisymmetric) system. Triaxiality must therefore be defined from the relative axis lengths. Hence, triaxiality (T) is defined in terms of minor-to-major axis ratio (s) and intermediate-to-major axis ratio (q) parameters and is given in Equation~(\ref{eq:shape_param_equation_T}). 

\begin{equation}
    T \equiv \frac{1 - q^2}{1 - s^2} \equiv \frac{a^2-b^2}{a^2-c^2}
    \label{eq:shape_param_equation_T}
\end{equation}

It ranges from 0 to 1. The triaxiality value describes whether the ellipsoid is oblate, prolate, or in between. Conventionally, an ellipsoid is called oblate if $0 < T < 0.33$, prolate if $0.67 < T < 1.0$ , and triaxial for intermediate values.

\subsection{Important Galaxy Properties: stellar mass and gas mass fraction} 

We choose the total stellar mass ($M_\star$) of a galaxy and its gas-to-baryon mass ratio ($f_{\rm gas}$) as two important galaxy properties to explore the dependence of the shape parameter correlations between the DM halo and the stellar disk. \del{For the orientation of their shapes, we use the angular momentum of both components.}

We use precomputed values of stellar mass and gas mass from the IllustrisTNG website \citep{ 2019ComAC...6....2N, 2019MNRAS.490.3196P,2019MNRAS.490.3234N}. We adopt the total stellar mass ($M_\star$) and gas mass ($M_{\rm gas}$) from \texttt{SubhaloMassType} field, which  accounts for the total stellar mass and the total gas mass of a subhalo (i.e., galaxy). From these two quantities, we define the gas to baryon mass ratio ($f_{\rm gas}$) as the ratio of the total gas mass to the sum of the total gas and total stellar mass ($f_{\rm gas} = M_{\rm gas}/(M_\star + M_{\rm gas})$).

\subsection{Angular Momentum: Stellar disk and DM halo} 

We calculate the angular momenta of the stellar disk and the DM halo separately, using the stellar and DM particles within a sphere of twice stellar half-mass radius ($2\,r^{\star}_{1/2}$). Using the standard definition, we calculate the angular momentum given by Equation (\ref{eq:angular_momentum}).

\begin{equation}
    \mathbf{J} = \sum_{i} m_{i} \left( \mathbf{r}_{i} \times \mathbf{v}_{i} \right)
    \label{eq:angular_momentum}
\end{equation}

\noindent where $m_{i}$, $\mathbf{r}_{i}$, and $\mathbf{v}_{i}$ are 
the mass, position vector, and velocity vector of the $i$-th particle, respectively, and the sum runs over all stellar or DM particles  within $2\,r^{\star}_{1/2}$. Here, $\mathbf{r}_{i}$ is
measured with respect to the galactic center, defined as the potential minimum of the galaxy, and $\mathbf{v}_{i}$ is measured with respect to the center-of-mass velocity of the galaxy. We use this quantity in the orientation analysis of Section~\ref{subsec:Connection of Orientation between Stellar Disk and DM Halo}.

\label{subsec:Important Galaxy Properties}

\subsection{Environmental Disturbance: Merger and Tidal Effects} 
\label{subsec:Environmental disturbance}

\textbf{Merger Strength (MR):} To identify galaxies that have experienced a significant merger, we use the
mean stellar mass ratio of merger events in the preceding $5\,\mathrm{Gyr}$,
$\mu \equiv \; $\texttt{MeanStellarMassRatioLast5Gyr} , taken directly from
the public IllustrisTNG merger-history catalogs built from the SubLink merger trees \citep{2015MNRAS.449...49R}. For a merger with progenitor stellar masses $M_1 \geq M_2$, the mass ratio is defined as $\mu = M_2/M_1 \leq 1$, so that $MR$ is the mean value of $\mu$ over all merger events completed by the target galaxy within the last $5\,\mathrm{Gyr}$.

We classify a galaxy as merger-disturbed if $MR \geq 0.1 $ and merger-quiescent (with respect to this criterion) otherwise. The
threshold of $0.1$ corresponds to the standard $1{:}10$ mass-ratio boundary
below which a merger's morphological and dynamical impact is generally
considered negligible, while mass ratios above this value are associated
with measurable structural perturbation of the descendant galaxy
\citep{2014MNRAS.445.2198O}. Values of $MR$ above $\sim 0.25$ ($1{:}4$) would additionally qualify as major mergers in this scheme, but we adopt
the more conservative $1{:}10$ boundary. Our quiescent sample also excludes galaxies whose structure may have been perturbed by intermediate or sub-major mergers. \\[1pt]

\textbf{Tidal Strength ($\tau$):} In addition to discrete merger events, we account for the ongoing tidal
forcing of close neighbors. Following
the tidal-strength formalism introduced by \citet{2014MNRAS.445.2198O} and adopted by the AMIGA isolation criterion \citep{2007A&A...472..121V}, we define, for a probe
radius $r_p$,

\begin{equation}
  \tau(r_p) \;=\; \frac{M_{\rm neigh}}{M_{\rm enc}(r_p)} \left(\frac{r_p}{D}\right)^{3} 
  \label{eq:tau-def}
\end{equation}

\noindent
where $M_{\rm neigh}$ is the stellar mass of the neighboring galaxy, $D$ is the 3D physical separation between the target and the neighbor, and 
$M_{\rm enc}(r_p)$ is the stellar mass of the target galaxy enclosed within $r_p$. We evaluate Equation~(\ref{eq:tau-def}) at the disk-scale probe radius $r_p = 2\,r^\star_{1/2}$, where $r^\star_{1/2}$ is the stellar half-mass radius of the target galaxy, at each snapshot over the preceding 3 Gyr ($TNG50$ snapshots 81--99, corresponding to $0 \leq z \lesssim 0.24$), within a search volume of physical radius 1~Mpc, taking the maximum value of $\tau$ over both neighbors and snapshots as the galaxy's tidal-strength value. We classify a galaxy as tidally disturbed if $\tau \geq 0.001 $ and tidally quiescent otherwise (with respect to this criterion). The choice of $\tau_{\rm cut} = 0.001$ is justified in Appendix~\ref{app:Justification of tau}. Galaxies that fall into neither the merger nor the tidal category are considered isolated galaxies. \\[2pt]

\begin{figure*}
    \centering
    \includegraphics[width=1.00\linewidth]{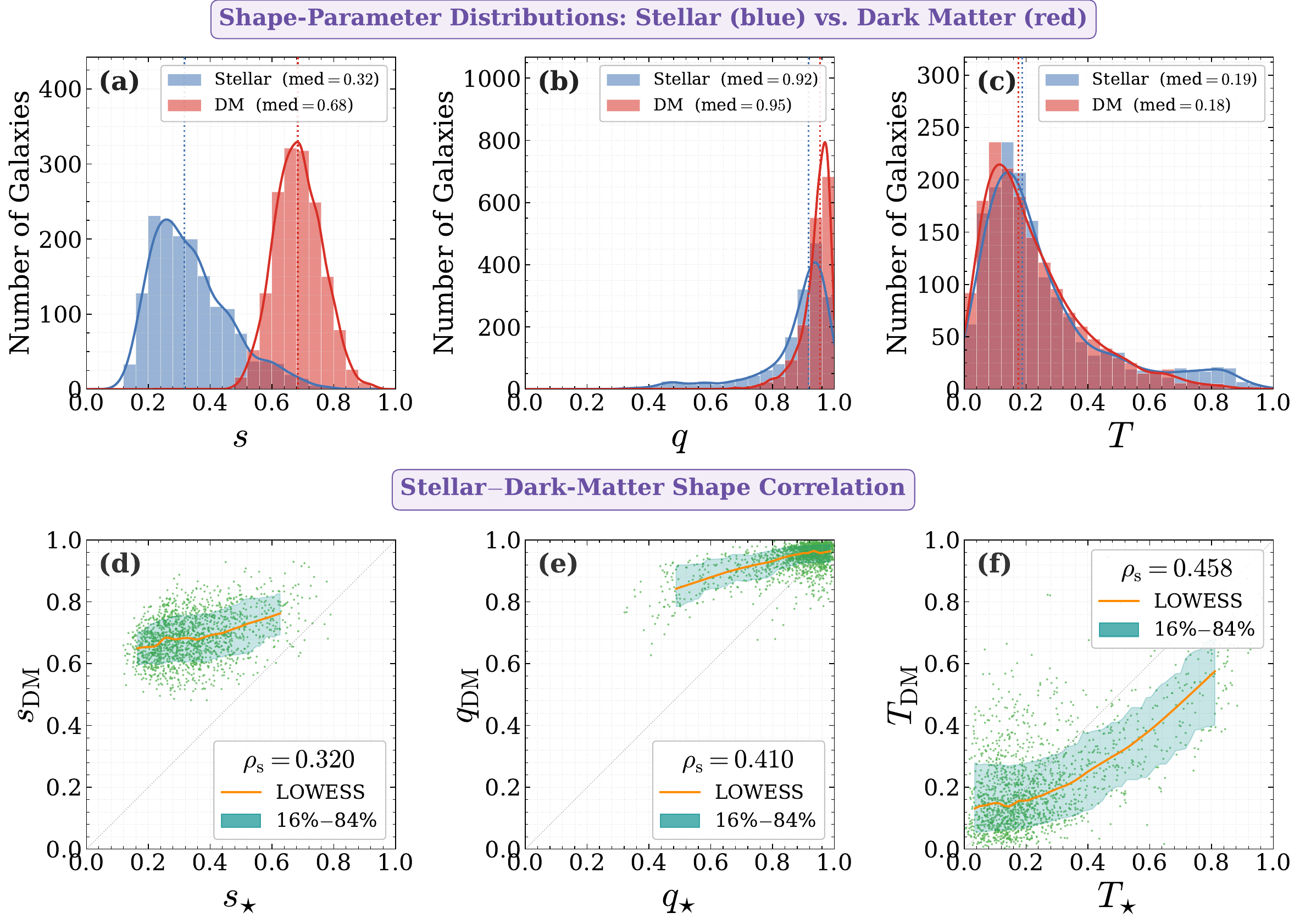}
    \caption{Shape parameter distributions (top row) and disk--halo shape correlations (bottom row) for the full disk sample ($N = 1614$) at redshift $z = 0$ within the volume of stellar half-mass radius $(r^{\star}_{1/2})$ (circularity fraction $> 40\%$). \textit{Top panels (a)--(c):} Distributions of the minor-to-major axis ratio $s = c/a$, intermediate-to-major ratio $q = b/a$, and triaxiality $T = (1-q^2)/(1-s^2)$ for the stellar disk (blue) and DM halo (red); solid curves show the KDE for each distribution. \textit{Bottom panels (d)--(f):} Stellar disk value versus DM halo value for the same shape parameters. The solid curve is the LOWESS median and the shaded band encloses the rolling 16th--84th percentile range. The Spearman rank correlation coefficient $\rho_{\rm s}$ is quoted in each panel. The LOWESS smoothing is set by two parameters, the smoothing fraction $f$ and the number of iterations; we use $f = 0.2$ and three iterations. \\[2pt]}
    \label{fig:Shape correlations for full disc galaxy sample}
\end{figure*}

\section{Results} \label{sec:Results}

In this section, we show the results of our analysis. We first show the distribution of the shape parameters for both the disk and the halo and how they relate to each other for our full sample of disk galaxies. Then, we show the correlations of shape parameters between the DM halo and the stellar disk for different categories of subsamples based on the stellar mass, gas mass fraction, and environment. We also show the variation of shape correlations with galactocentric distance. Finally, we examine the relative orientation of the disk and halo, as well as their angular momenta, and the dependence of the shape correlations on these orientations.

\begin{figure*}
    \centering
    \includegraphics[width=0.95\linewidth]{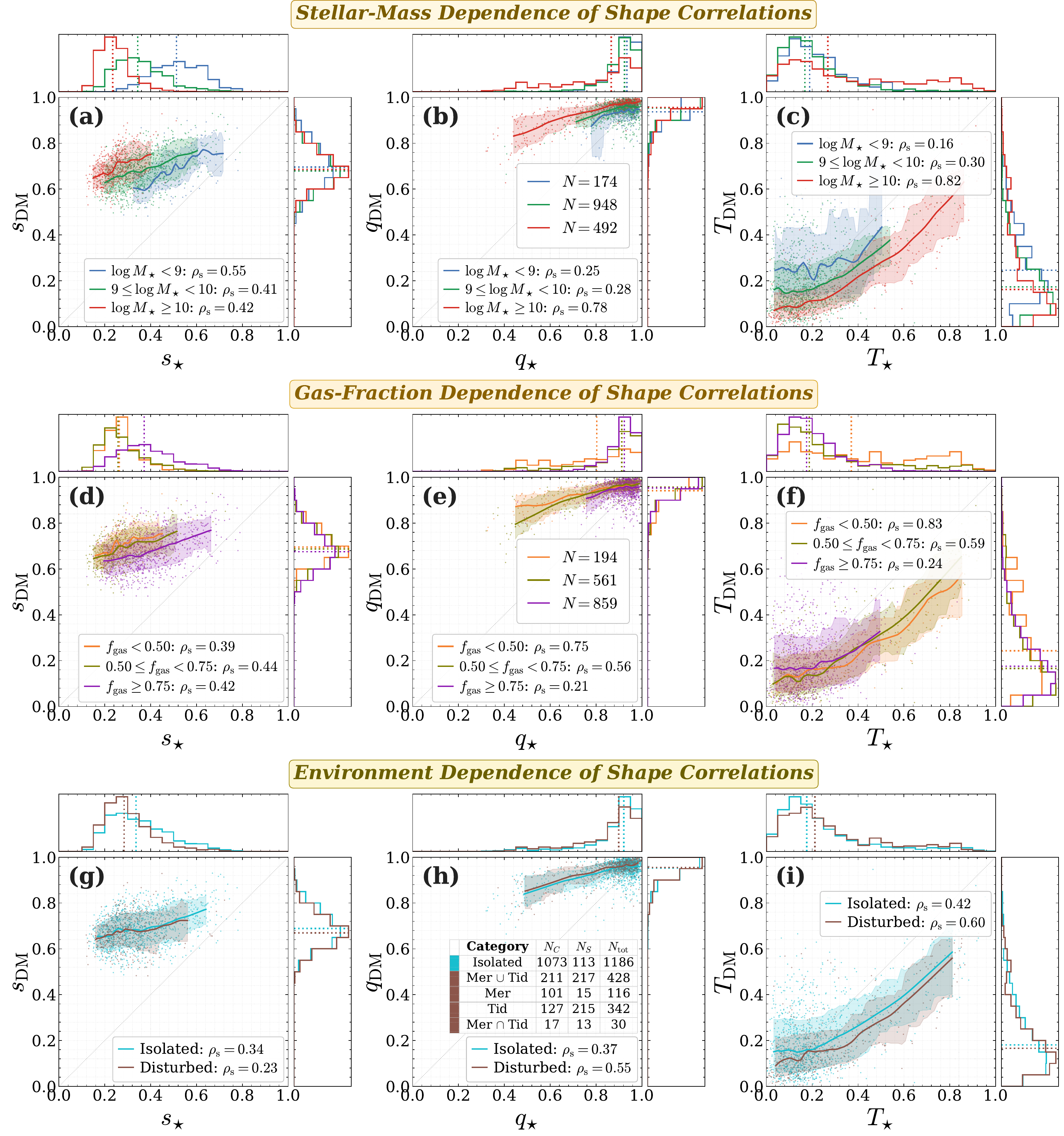}
    \caption{Disk--halo shape correlations for the full disk sample ($N = 1614$) at redshift $z = 0$ \del{divided} \new{split} by stellar mass (top row), gas mass fraction (middle row), and environment (bottom row)\new{, for $s = c/a$ (left), $q = b/a$ (centre) and $T = (1-q^2)/(1-s^2)$ (right)}. \del{Each column shows a different shape parameter: $s = c/a$ (left), $q = b/a$ (center), and $T = (1-q^2)/(1-s^2)$ (right).} \textit{Top row (a)--(c):} \del{Three stellar mass bins:} \new{We have three subsamples based on stellar mass:} $\log(M_\star/M_\odot) < 9$ (blue, $N = 174$), $9 \leq \log(M_\star/M_\odot) < 10$ (green, $N = 948$), and $\log(M_\star/M_\odot) \geq 10$ (red, $N = 492$). \del{Higher-mass disks show stronger disk--halo shape correlations in $q$ and $T$ and both their stellar and DM components reach higher triaxiality values; lower-mass systems have less oblate stellar disks than the higher mass galaxies.} \new{Massive disks show the strongest correlations in $q$ and $T$ and extend to higher stellar triaxiality, while low-mass disks are thicker (higher $s_\star$).} \textit{Middle row (d)--(f):} \del{Three gas mass fraction bins:} \new{Three subsamples based on gas mass fraction:} $f_{\rm gas} < 0.50$ (orange, $N=194$), $0.50 \leq f_{\rm gas} < 0.75$ (olive, $N=561$), and $f_{\rm gas} \geq 0.75$ (purple, $N = 859$), where $f_{\rm gas} = M_{\rm gas}/(M_\star + M_{\rm gas})$. \textit{Bottom row (g)--(i):} Isolated (cyan, $N = 1186$) versus disturbed (merger or tidal; brown, $N = 428$) \del{disk} galaxies\new{; the table in panel (h) splits each category into centrals ($N_C$) and satellites ($N_S$). Disturbed galaxies have slightly flatter and more triaxial stellar disks, while their halo shapes are nearly the same as those of isolated galaxies}. \del{Disturbed galaxies show slightly higher median $q_{DM}$ and lower median $T_{DM}$ than isolated galaxies, suggesting that environmental perturbations make the halo slightly less triaxial by decreasing its asymmetry near the stellar disk plane. The median $s_{DM}$ is nearly similar for both of them. In all panels.} \new{ In each panel}, the solid curve is the LOWESS median, the shaded band \del{encloses} is the 16th--84th percentile range, and \new{$\rho_{\rm s}$} is the Spearman rank correlation coefficient.\del{$\rho_{\rm s}$ is quoted in the legend.} \new{Histograms along the top and right axes show the distributions of the stellar and DM shape parameters for each category, normalized to unit area; dotted lines mark the medians.}}
    \label{fig:SQT_combined_3x3}
\end{figure*}

\subsection{Shape Parameter Distributions and Disk--Halo Correlations: Full Sample}
\label{subsec:Shape Parameter Distributions and Disk--Halo Correlations}

Figure~(\ref{fig:Shape correlations for full disc galaxy sample})  presents the shape parameter distributions
and the disk--halo shape correlations for the full disk galaxy sample ($N = 1614$)
at redshift $z = 0$. The top panels show the distribution of the shape parameters $s$, $q$ and $T$ within the volume of the stellar half-mass radius $(r^{\star}_{1/2})$ for the stellar disk (blue) and the DM halo (red) from left to right, respectively. We overlay a Kernel Density Estimate (KDE) on each histogram to better visualize the underlying continuous distribution of the shape parameters. The median is shown as a dotted vertical line for each distribution, and its value is in the legend of the respective panel for stellar disk and DM halo.

The bottom panels of Figure~(\ref{fig:Shape correlations for full disc galaxy sample}) show the correlations of the shape parameters between the stellar disk ($s_{\star}$, $q_{\star}$, $T_{\star}$) and the DM halo ($s_{DM}$, $q_{DM}$, $T_{DM}$) from left to right, respectively, for this galaxy sample. Here, each of the scatter points represents an individual galaxy. The solid dark orange curve shows the Locally Weighted Scatterplot Smoothing (LOWESS) median trend for each shape parameter. The shaded regions are bounded by the 16th--84th percentile curves. The Spearman correlation coefficient ($\rho_{s}$) is calculated for the correlation of each shape parameter between the stellar disk and the DM halo and is shown in the legend of the respective panel. \new{We note that the LOWESS curves and percentile bands, here and in the subsequent figures, describe the trend and scatter of the DM shape parameter at fixed stellar shape parameter. This choice is made only for presentation: the disk and the halo shape each other through their mutual gravitational interaction, so neither is truly independent. Exchanging the axes would change the LOWESS curves and percentile bands, but not the Spearman coefficients $\rho_{\rm s}$, which are symmetric in the two variables and on which the correlation strengths quoted in this paper are based.}

The top panels of Figure~(\ref{fig:Shape correlations for full disc galaxy sample}) show that the stellar disk and the DM halo span similar ranges in both $q$ and $T$, but their $s$  distributions are clearly separated (median $s_\star= 0.32$ and median $s_{DM}= 0.68$). \new{A small fraction of the sample (184 galaxies, 11\%) has $s_\star > 0.5$. Inspecting these galaxies individually, we find that they are mainly low-mass ($\log M_\star/M_\odot < 9.5$), gas-rich galaxies that are only marginally rotationally supported (median $f_\epsilon = 0.44$) and some of them host a prominent bulge (median $2f(\epsilon<0) = 0.38$, compared with 0.22 for the rest of the sample). Assuming the bulge has a symmetric circularity distribution, its prograde part mirrors the retrograde part. The bulge fraction is thus $2f(\epsilon<0)$, where $f(\epsilon<0)$  is the fraction of stars on retrograde orbits. Their stellar minor axes remain aligned with the stellar angular momentum (median offset $4^\circ$). However, $s_\star$ decreases outward: 144 of the 184 have $s_\star \leq 0.5$ at $2\,r^{\star}_{1/2}$. They are therefore thick, dynamically hot disks, consistent with observations of low-mass disk galaxies. Their small sizes ($r^{\star}_{1/2} \approx 8\, \times$ softening lengths) suggest that spurious numerical heating may also contribute.} 

\del{This is quite expected as the stars are generally in a disk, but the DM halo particles are more dispersion dominated than stars.} The bottom panels of Figure~(\ref{fig:Shape correlations for full disc galaxy sample}) show that all shape parameters (s, q and T) are positively correlated, with Spearman rank coefficients $\rho_{\rm s}(s) = 0.32$, $\rho_{\rm s}(q) = 0.41$, and $\rho_{\rm s}(T) = 0.46$. The highest correlation is seen in the triaxiality parameter $T$, compared to the individual axis ratios ($s$, $q$) alone. We note that because $T$ is defined as a function of $s$ and $q$ (Equation~\ref{eq:shape_param_equation_T}), part of this elevated correlation may reflect the combined statistical behavior of $s$ and $q$ rather than an independent physical signal, though the consistency of this pattern across all subsamples (Sections~\ref{subsec:ependence of Disk--Halo Shape Correlations on Galaxy Properties and Environment}--\ref{subsec:Connection of Orientation between Stellar Disk and DM Halo}) suggests it is not purely an artifact.

\subsection{Dependence of Disk--Halo Shape Correlations on Galaxy Properties and Environment} \label{subsec:ependence of Disk--Halo Shape Correlations on Galaxy Properties and Environment}

In Figure~(\ref{fig:SQT_combined_3x3}), top three panels show how the disk–halo shape correlations depend on stellar mass ($M_{\star}$), the middle three on gas mass fraction ($f_{gas}$) and the bottom three on environment. In each category, we show one panel for each shape parameter ($s$, $q$, and $T$). In the following subsections, we discuss on these in detail.

\subsubsection{Dependence on Stellar Mass ($M_{\star}$)} \label{subsubsec:Dependence on Stellar Mass}

We divide the sample into three stellar mass bins, and these are $\log M_\star/M_\odot < 9 ;\ 9-10;\ \geq 10 $ which we refer to as low-mass, intermediate-mass and high-mass galaxies. The numbers of galaxies in these respective bins are $174$, $948$ and $492$. The top panels of Figure~(\ref{fig:SQT_combined_3x3}) show how the shape correlations vary across the three mass bins. The scatter points, LOWESS median curve, and the shaded areas of 16th--84th percentile of ($s$, $q$, $T$) are shown in blue, green, and red for the three mass bins, respectively. The Spearman correlation coefficient ($\rho_{s}$) for each shape parameter and each stellar mass category is shown in the legend of these panels.

All shape parameters show positive correlation in all stellar mass bins. For high-mass galaxies ($M_{\star} \geq 10^{10} M_\odot$), the spread in $s_{\star}$ ($0.15-0.4$) is smaller, whereas low to intermediate mass galaxies show more variation in $s_{\star}$ ($0.2-0.7$). The opposite trend is observed in both $q_{\star}$ and $T_{\star}$. The high-mass galaxies cover wide ranges in $q_{\star}$ ($0.45-1$) and $T_{\star}$ ($0-0.9$) whereas low- to intermediate-mass galaxies vary within narrower ranges in $q_{\star}$ ($0.75- 1$) and $T_{\star}$ ($0-0.5$). The median $q$ and $T$ curves of high-mass galaxies are clearly distinct from those of low- and intermediate-mass galaxies. The median $s$, median $q$ and median $T$ curves span wider ranges for high-mass galaxies than low- and intermediate-mass galaxies. These ranges and values of shape parameters suggest that the dark matter halos are less round (more triaxial) in massive galaxies than in lower-mass galaxies. In the case of high-mass galaxies ($M_{\star} \geq 10^{10} M_\odot$), the correlations of the shape parameters $q$ and $T$ are strong ($\rho_s(q) = 0.78 $, $\rho_s(T) = 0.82$), whereas those for low- and intermediate-mass galaxies are weak ($\rho_s(q) = 0.25, 0.28 $ and $\rho_s(T) = 0.16, 0.30$ for the low and intermediate mass galaxies, respectively). Notably, parameter $s$ shows the opposite trend: $\rho_s(s)$ is highest for the low-mass bin ($0.55$) and lowest for the high-mass bin ($0.42$), indicating that while massive galaxies' halos and disks are strongly coupled in triaxial structure, their overall flattening ($s = c/a$) is less tightly coupled. \new{This higher $\rho_{\rm s}(s)$ in the low-mass bin is mainly driven by the thick low-mass disks with $s_\star > 0.5$ (Section~\ref{subsec:Shape Parameter Distributions and Disk--Halo Correlations}); without them it is 0.32, similar to the other mass bins.}

\begin{figure*}
    \centering
    \includegraphics[width=1\linewidth]{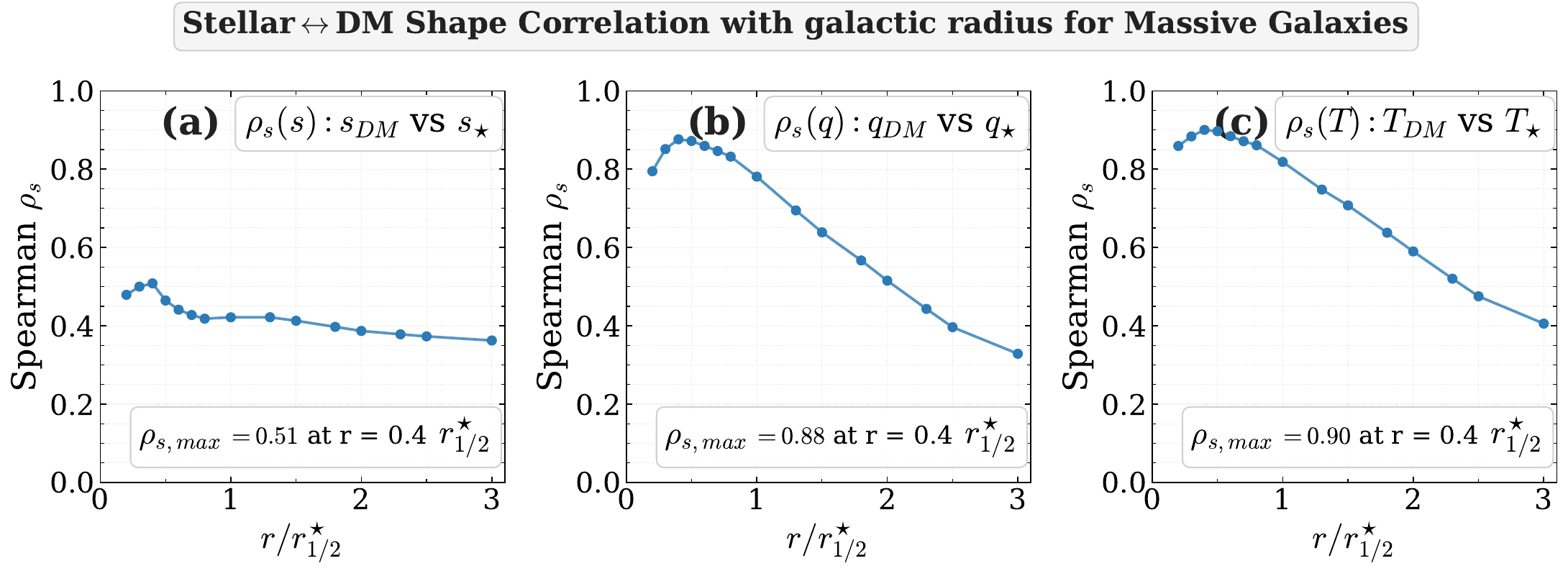}
    \caption{Spearman rank correlation coefficients ($\rho_{\rm s}$) between stellar and dark matter shape parameters ($s$, $q$, and $T$) are plotted from left to right, respectively,\del{with radius multiplier ($r/r^{\star}_{1/2}$)} \new{as a function of radius $r/r^{\star}_{1/2}$, with shapes measured within the enclosed ellipsoid of that radius,} for massive galaxies with stellar mass $\log\,(M_{\star}/\mathrm{M_{\odot}}) \geq 10$. \\[1pt]}
    \label{fig:Spearman rank correlation coefficient with radius}
\end{figure*}

\subsubsection{Dependence on Gas Mass Fraction ($f_{\rm gas}$) }

The middle row of Figure~\ref{fig:SQT_combined_3x3} shows a similar analysis in which the sample is instead divided into three categories by gas to baryon mass ratio (i.e., gas mass fraction), $f_{\rm gas} = M_{\rm gas}/(M_\star + M_{\rm gas})$. These three categories are obtained by imposing the following selection criteria: $f_{\rm gas}$  $< 50\%$, $50- 75\%$, $\geq 75\%$ which we call gas-poor, moderately gas-rich, and gas-rich galaxies. The numbers of galaxies in the respective categories are $194$, $561$ and $859$. The scatter points, LOWESS median curve, and 16th--84th percentile shaded areas are shown in orange, olive, and purple for the three categories, respectively. The Spearman correlation coefficient ($\rho_{s}$) for each shape parameter and each gas mass fraction category is shown in the legend of the respective panel.

The correlations of the shape parameters for all categories are positive. The gas-poor galaxies ($f_{\rm gas} < 0.5 $) show smaller spreads in $s_{\star}$ ($0.2-0.5$) than gas-rich galaxies ($0.2-0.7$). However, gas-rich galaxies ($f_{\rm gas} \geq 0.75$) show smaller spreads in $q_{\star}$ ($0.8-1$) and $T_{\star}$ ($0-0.5$), whereas gas-poor galaxies show a larger spread in  $q_{\star}$ ($0.45-1$) and $T_{\star}$ ($0-0.85$). The gas-rich galaxies ($f_{\rm gas} \geq 0.75$) show the weakest disk--halo correlations in $q$ and $T$, with $\rho_{\rm s}(q) = 0.21$ and $\rho_{\rm s}(T) = 0.24$, whereas for gas-poor systems ($f_{\rm gas} < 0.50$) the corresponding correlations are strong with $\rho_{\rm s}(q) = 0.75$ and $\rho_{\rm s}(T) = 0.83$. The $s$ correlation is comparable across gas-fraction bins ($\rho_{\rm s}(s)$ $=$  $0.39$, $0.44$, and $0.42$ for $f_{\rm gas} < 50\%, 50-75\%, \geq 75\% $, respectively). Thus, gas-poor disks are more strongly coupled to their halos in overall elongation and triaxiality ($q$ and $T$), but their flattening ($s$) is less correlated.

One reason the gas-rich galaxies differ from other two classes in halo shape parameters may be that they are mainly dwarf galaxies with shallow potential wells. We discuss this in detail in Section~(\ref{sec:Summary and Discussion}).

\subsubsection{Dependence on Environment: Merger and tidal Effects}

The bottom three panels of Figure~(\ref{fig:SQT_combined_3x3}) show a similar analysis, in which the galaxies in the full sample are divided into two categories by environment. The isolated sample consists of galaxies that have evolved secularly over
the last 3 Gyr without significant external disturbance; the disturbed sample consists of galaxies that have undergone mergers or/and tidal interactions. 
There are $1{,}186$ isolated galaxies and $428$ disturbed galaxies in the full sample. These panels compare the shape-parameter correlations of the two samples.

For all shape parameters, the correlations remain broadly comparable between the two samples, although modest differences are seen for individual parameters (detailed below). The spread of the shape parameters $s_{\star}$, $q_{\star}$ and $T_{\star}$ is large in both categories. The minor-to-major axis ratio ($s$) shows a weaker disk--halo correlation for the disturbed galaxy sample ($\rho_{\rm s} = 0.23$) than for isolated galaxies ($\rho_{\rm s} = 0.34$).
In contrast, the intermediate-to-major ratio ($q$) and the triaxiality ($T$)
show slightly higher correlations for disturbed systems
($\rho_{\rm s}(q) = 0.55$, $\rho_{\rm s}(T) = 0.60$) compared to isolated galaxies ($\rho_{\rm s}(q) = 0.37$, $\rho_{\rm s}(T) = 0.42$).
This suggests that while mergers and tidal interactions reduce the coupling in the overall flattening ($s$) of the disk--halo system, they enhance the co-variation in the intermediate-to-major axis ratio ($q$) and triaxiality ($T$), possibly through tidal torquing and merger effects that simultaneously distort both components.

\begin{figure*}
    \centering
    \includegraphics[width=1\linewidth]{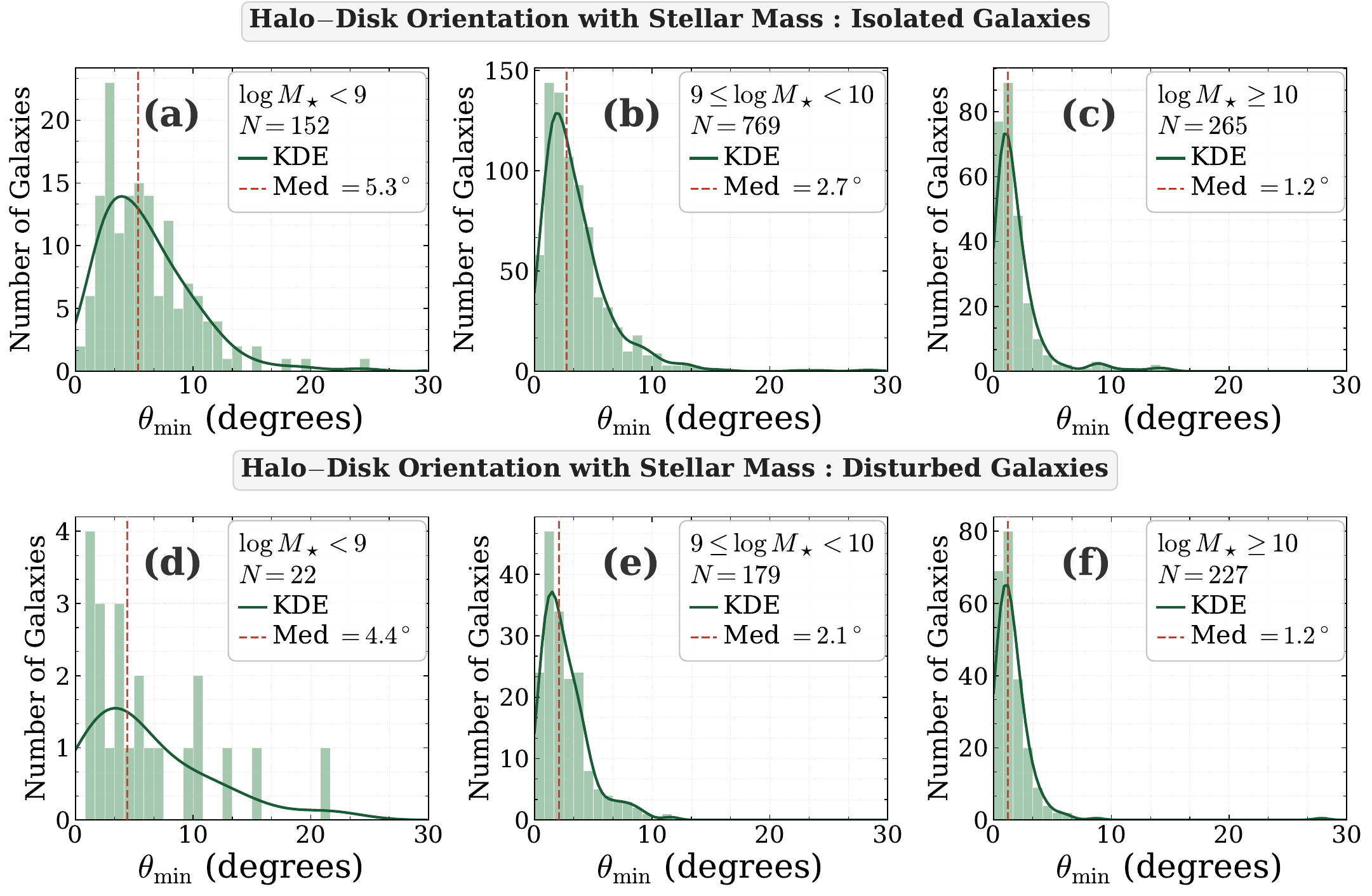}
    \caption{Distribution of the stellar disk--DM halo minor principal axis alignment angles for isolated ($N = 1186$) and disturbed
    (merger and/or tidal, $N = 428$) disk galaxies at $z = 0$. Top row presents the galaxy sample  having isolated environment while bottom row presents that for disturbed environment. Each column shows the analysis of each of three stellar mass categories. Panels (a), (b), (c) show the misalignment angles between the stellar and DM minor axes ($\theta_{\rm min}$, $0^\circ$--$30^\circ$) for stellar mass $\log M_\star/M_\odot < 9 ;\ 9-10;\ \geq 10 $, respectively for isolated galaxy sample. The green histogram shows the distribution, the dark green curve is the KDE, and the vertical red dashed line marks the median and the value is quoted in the respective panel. Both categories show a strong preference for small $\theta_{\rm min}$ for high-mass galaxies, indicating that the minor axes of the stellar disk and DM halo are preferentially co-aligned in massive system. Panels (d), (e) and (f) present similar analysis for disturbed galaxy sample. The outcomes are almost similar to those of isolated systems which indicates that the co-alignment of the disk and halo minor axes is unaffected or weakly affected by environmental perturbations. \\[1pt]}
    \label{fig:Distribution of angles of Minor and Major axis}
\end{figure*}

\begin{figure*}
    \centering
    \includegraphics[width=1\linewidth]{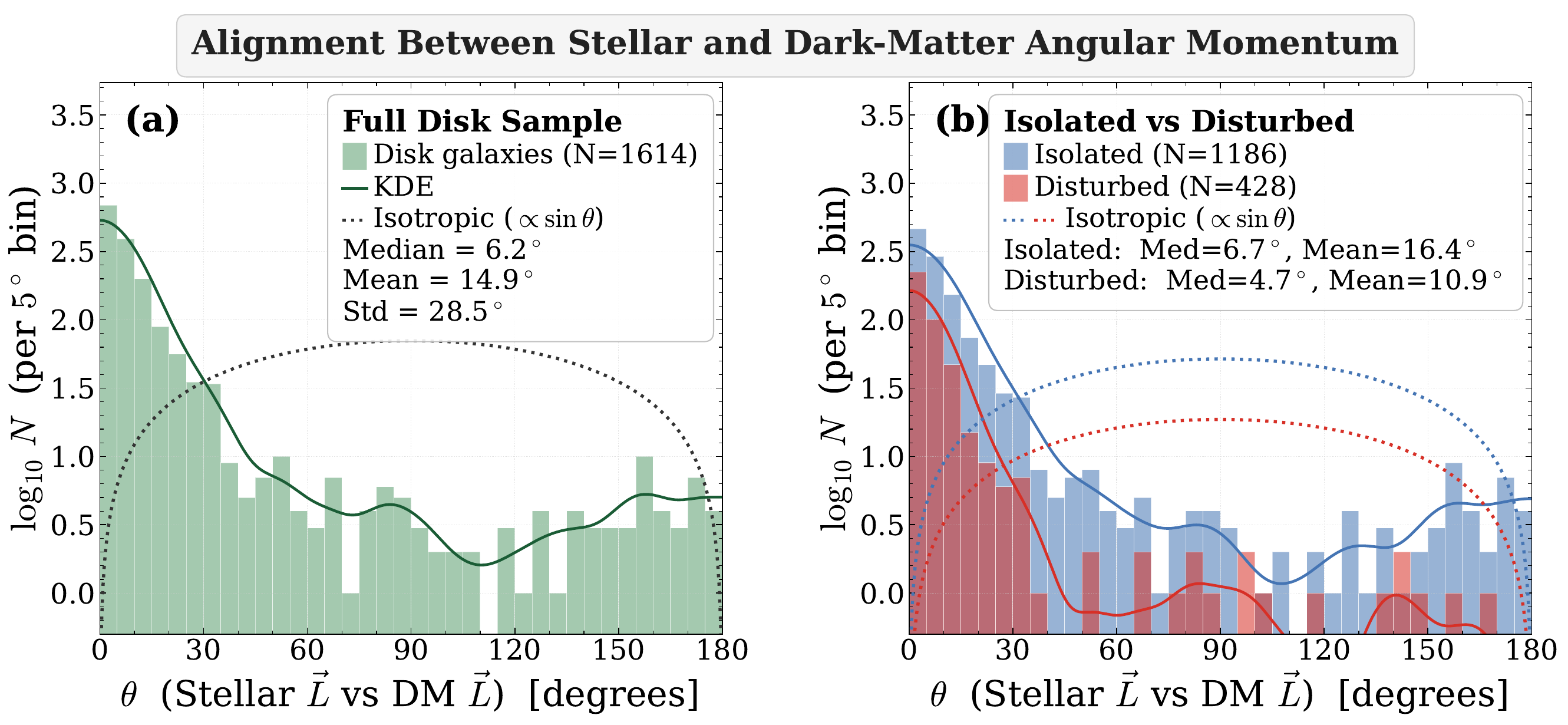}
    \caption{Distribution of the angle $\theta$ between the stellar and DM
    specific angular momentum vectors within $2\,r^\star_{1/2}$ at redshift $z=0$, for (\textit{a}) the full disk sample and (\textit{b}) isolated (blue) versus disturbed (merger or tidal; red) disk galaxies.\del{The $y$-axis is in natural logarithmic scale; the dotted horizontal line marks the uniform (isotropic) reference. The median of each distribution is quoted in the respective panel.} \new{The $y$-axis shows $\log_{10}$ of the number of galaxies per $5^\circ$ bin; solid curves are boundary-reflected Gaussian KDEs, and dotted curves the isotropic expectation ($\propto\sin\theta$) for each sample. Summary statistics are quoted in each panel.}\\[1pt] }
    \label{fig:Distribution of angle of angular momentum}
\end{figure*}

\subsection{Shape Parameters' Correlations across Radius for Massive Galaxies ($\log M_\star/ M_\odot \geq 10$)}

Figure~(\ref{fig:Spearman rank correlation coefficient with radius}) shows Spearman correlation coefficient ($\rho_s$) as a function of radius, in units of the stellar half-mass radius ($r^{\star}_{1/2}$) for massive galaxies ($\log M_{\star}/M_{\odot} \geq 10$). Panels (a), (b), and (c) of Figure~(\ref{fig:Spearman rank correlation coefficient with radius}) show the variations of parameters s, q and T, respectively, for the $492$ massive galaxies. \new{Since EVIM uses all the particles enclosed within the ellipsoid, and the reduced inertia tensor weights each particle by $1/r_{\rm ell}^2$, the shape measured at a given radius is not independent of the shape at smaller radii. Hence, the measurement at large radii retains part of the very strong correlation of the inner halo ($\rho_{\rm s} \approx 0.9$ for $q$ and $T$ at $0.4\,r^{\star}_{1/2}$), even if the outer halo itself is unrelated to the disk. The values of $\rho_{\rm s}$ at large radius should therefore be regarded as upper limits on the disk--halo coupling of the outer halo. To estimate how much of the correlation is inherited, we computed partial Spearman coefficients at each radius, controlling for the stellar and DM shapes at $0.4\,r^{\star}_{1/2}$. At $r^{\star}_{1/2}$, the partial coefficients are $0.41$ ($q$) and $0.42$ ($T$), about half of the plain values ($0.78$ and $0.82$), and at $3\,r^{\star}_{1/2}$ they are $0.27$ and $0.28$ ($p < 10^{-9}$). Thus, a substantial part of the correlation measured beyond the inner halo is inherited from it, although a weaker but significant correlation remains.}

The Spearman rank correlation of parameter $s$ attains a maximum at radius~$\sim 0.4\,r^{\star}_{1/2}$ and decreases sharply by radius $\sim 0.75\, r^{\star}_{1/2}$. Beyond that, it remains nearly constant. This is because the stellar disk surface density falls beyond $r^{\star}_{1/2}$. The $q$ and $T$ correlations both rise up to $\sim 0.4\, r^{\star}_{1/2}$ and then decline monotonically with radius. For parameter $s$, the correlation strength is generally weak, peaking near $0.5$ whereas the $q$ and $T$ correlations are strong in inner region of the galaxy ($\rho_{\rm s}(q) \gtrsim 0.80$, $\rho_{\rm s}(T) \gtrsim  0.80$) and gradually fall with increasing radius.

\subsection{Connection of Orientation between Stellar Disk and DM Halo}
\label{subsec:Connection of Orientation between Stellar Disk and DM Halo}

Along with the shape, we also investigate the orientation of the stellar disk and how it aligns with that of the DM halo. The stellar disk orientation is defined by the axis normal to the disk plane, which generally coincides
with its minor axis. To probe the orientations of the stellar disk and DM halo, we study two important quantities: the minor axes of the shape ellipsoids and the angular momenta of the disk and halo. We perform this analysis after dividing the full galaxy sample into the three stellar mass bins to understand the effect of stellar mass on the disk--halo orientation.

\subsubsection{Minor Axis Alignment across Stellar Mass Bins}

Figure~(\ref{fig:Distribution of angles of Minor and Major axis}) presents the distribution of misalignment angles ($\theta_{min}$)  between the minor axis of the stellar disk ellipsoid and the minor axis of the DM halo ellipsoid for isolated and disturbed galaxies in three stellar mass categories within $r = r^\star_{1/2}$. The panels (a), (b) and (c) show the distribution of misalignment angles for the isolated galaxies with $\log M_\star/M_\odot < 9 ;\ 9-10;\ \geq 10 $, respectively. The solid green curves show the Kernel Density Estimate (KDE), and the red vertical dashed line marks the median, whose value is given in the legend of each respective panel. Similarly, panels (d), (e) and (f) present the same analysis for the sample of disturbed galaxies.

Top panels (a)--(c) show that the massive galaxies are more strongly co-aligned than low-mass galaxies. In low-mass galaxies, the misalignment angles span a wide range ($0^\circ \texttt{-} 15^\circ $) whereas in higher-mass galaxies the range narrows to $0^\circ  \texttt{-} 5^\circ $. A similar trend is also observed for disturbed galaxies. Thus, both environments show a similar preference for small minor-axis misalignment angles $\theta_{\rm min}$, confirming that, for most galaxies, the minor axes of the stellar disk and the DM halo are preferentially co-aligned ($r < r^\star_{1/2} $) regardless of environment. The similarity between the distributions of $\theta_{\rm min}$ for isolated and disturbed systems indicates that \del{the co-alignment of the disk and halo minor axes is similar or slightly affected by environmental perturbations.} \new{environmental perturbations have at most a weak effect, if any, on the co-alignment of the stellar disk and halo minor axes in the inner parts of galaxies.}

\subsubsection{Stellar--DM Angular Momentum Alignment}

Figure~(\ref{fig:Distribution of angle of angular momentum}) shows the distribution of the angle $\theta$ between the angular momenta of the stellar disk and the DM halo, computed from the particles inside a spherical volume of radius $2\,r^{\star}_{1/2}$. Unlike the shape calculation, which uses $r^{\star}_{1/2}$, we use a larger volume of radius $2\,r^{\star}_{1/2}$ for the angular momentum calculation, since angular momentum vectors require a larger enclosed particle sample to yield a statistically stable and well-converged estimate of the disk/halo spin axis, whereas the shape parameters are best captured within the smaller, geometrically well-defined inner disk region (\citealt{2015ApJ...812...29T}). \del{The number of galaxies in each angular bin for the halo--disk angular momentum alignment is shown in log scale along y axis.} \new{The $y$-axis shows $\log_{10}$ of the number of galaxies per $5^\circ$ bin, and the dotted curves show the isotropic expectation ($\propto \sin\theta$).} The full sample, shown in panel~(a), has a median misalignment of $6.2^\circ$, with a strong excess at small angles relative to \del{rest of the angles} \new{the isotropic expectation}, confirming that the angular momenta of the stellar disk and DM halo are also preferentially co-aligned at redshift $z = 0$. Panel~(b) shows the distributions for the isolated and disturbed sample separately. The sample of disturbed galaxies (red) shows a slightly smaller median misalignment ($4.7^\circ$) than the sample of isolated galaxies (blue) ($6.7^\circ$), suggesting that environmental interactions do not destroy, and may in some cases enhance, the angular momentum co-alignment within the inner halo. \new{This difference is statistically significant (Kolmogorov--Smirnov test, $p \approx 6\times10^{-6}$): $52\%$ of the disturbed galaxies have $\theta < 5^\circ$, compared with $39\%$ of the isolated ones.} This result is surprising, as halos are expected to be disturbed in galaxy interactions. \new{A possible explanation is that, during mergers and tidal encounters, the external torques act on both the stellar and the DM components and tend to bring their angular momenta into alignment whereas, between interactions, slower secular processes, such as the precession of the disk relative to the halo or the accretion of misaligned gas, can let the alignment drift.} \del{Another important result is that there is a significant fraction of galaxies that have angles $\theta > 120^{\circ}$, representing halo particles with net spin opposite to that of the stellar disk.} \new{A small but non-negligible population of galaxies has $\theta > 120^{\circ}$, i.e., galaxies whose inner halo spins largely opposite to the stellar disk. These make up $2.9\%$ of the full sample ($47$ galaxies), $3.5\%$ of the isolated ($41$) and $1.4\%$ of the disturbed galaxies ($6$), compared with $25\%$ expected for isotropic orientations. That almost all of these counter-aligned systems are isolated is consistent with the picture above.}

\begin{figure*}
    \centering
    \includegraphics[width=1\linewidth]{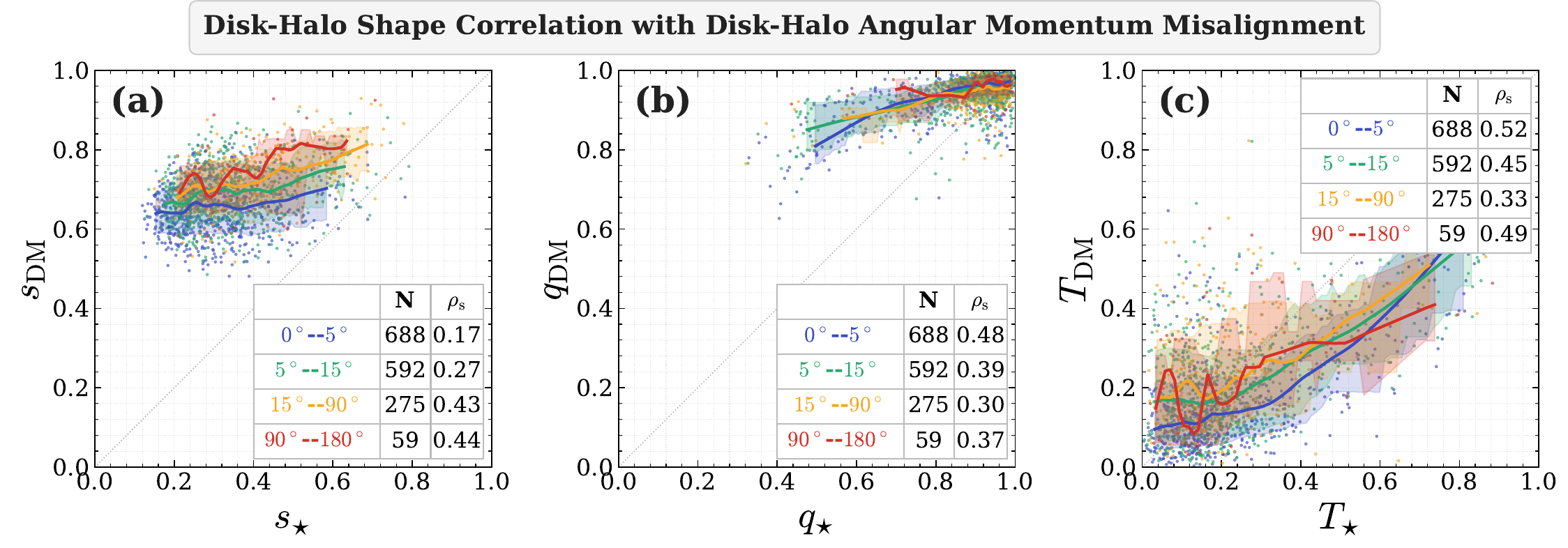}
    \caption{Similar to the shape analysis in Figure~(\ref{fig:SQT_combined_3x3}) but with galaxies divided into four categories based on the angle $\theta$ between the stellar and DM angular momentum vectors within $2\,r^\star_{1/2}$: $0^\circ$--$5^\circ$ (blue), $5^\circ$--$15^\circ$ (green), $15^\circ$--$90^\circ$ (orange), and $90^\circ$--$180^\circ$ (red). A separate LOWESS median is drawn for each category and the shaded band encloses the 16th--84th percentile range with the same color as median curve. \\}
    \label{fig:shape correlations coloured by angular momentum}
\end{figure*}

\subsubsection{Dependence of Shape Parameters' Correlations on Angular Momentum Alignment}

Figure~(\ref{fig:shape correlations coloured by angular momentum}) further examines the disk--halo shape correlations for four categories of galaxies defined by the angular momentum misalignment angle: $\theta < 5^{\circ}$ , $5^{\circ}- 15^{\circ}$,  $15^{\circ} - 90^{\circ}$, and  $90^{\circ}- 180^{\circ}$. Overall, the panels of Figure~(\ref{fig:shape correlations coloured by angular momentum}) are similar in format to those of Figure~(\ref{fig:SQT_combined_3x3}). These show that galaxies with large misalignment ($\theta = 15^\circ$--$90^\circ$ and $90^\circ$--$180^\circ$) have stronger disk--halo correlations in $s$ ($\rho_{\rm s} = 0.43$--$0.44$) than well-aligned systems ($\theta < 5^\circ$; $\rho_{\rm s}(s) = 0.17$). The triaxiality correlation shows the opposite behavior: $\rho_{\rm s}(T)$ is highest for the most aligned category ($0.52$ at $\theta < 5^\circ$) and decreases toward intermediate misalignment, with a modest upturn at $\theta > 90^\circ$ ($0.49$).
The intermediate-to-major ratio $q$ is relatively uniform across the three misaligned categories ($\rho_{\rm s} (q) \approx 0.30$--$0.39$) and slightly higher ($\rho_{\rm s} (q) \approx 0.48$) for $\theta < 5^\circ$ (there are four categories). \textbf{These trends suggest that angular momentum alignment preferentially couples the triaxial structure ($\mathbf{T}$) of the disk and the halo, whereas systems with misaligned angular momenta develop stronger correlations in their flattening ($\mathbf{s}$).} 

\new{The above result is consistent with the mass dependence found earlier, i.e., the triaxiality correlation is strongest for massive galaxies (Figure~\ref{fig:SQT_combined_3x3}), which also have the best-aligned minor axes (Figure~\ref{fig:Distribution of angles of Minor and Major axis}) and angular momenta. A close correspondence in triaxiality is difficult to maintain unless the disk and the halo are well aligned, since misaligned principal axes would produce mutual torques that make the disk precess relative to the halo and erode the correspondence in shape. The agreement between these independent results therefore suggests that, in well-aligned (and predominantly massive) systems, the stellar disk and the DM halo are in a dynamically coherent configuration, responding to a common, well-aligned inner galaxy potential.}  \\[0.5pt]

\section{Discussion} \label{sec:Summary and Discussion}

We have explored the morphological connection between the stellar disk and its dark matter halo at redshift $z = 0$ using data from the $TNG50$ simulation \citep{ 2019ComAC...6....2N, 2019MNRAS.490.3196P,2019MNRAS.490.3234N}. We used a sample of $1{,}614$ disk galaxies selected by stellar circularity fraction $f_\epsilon > 40\%$ and a minimum dark-matter-to-stellar-mass ratio, $f_{\rm dm} = M_{\rm DM}/M_\star \geq 1\%$. We adopted the EVIM shape calculation method from \cite{emami.etal.2021} to evaluate the shape of the stellar disk and the DM halo separately. We used the reduced inertia tensor to calculate the shape parameters $s = c/a$, $q = b/a$, and triaxiality $T = (1-q^2)/(1-s^2)$ within radius $r^{\star}_{1/2}$. We also determined the alignment of the angular momenta of the stellar and DM components within the radius $2\,r^{\star}_{1/2}$. We summarize our main results below. \\

\textbf{1.} \textbf{Shape correlation between the disk and the halo for the full sample:}~
All three disk--halo shape parameters ($s$, $q$, and $T$) show positive correlations for the full disk galaxy sample, with Spearman rank coefficients of $\rho_{\rm s}(s) = 0.32$, $\rho_{\rm s}(q) = 0.41$, and $\rho_{\rm s}(T) = 0.46$ within $r^{\star}_{1/2}$. The triaxiality parameter $T$ shows the strongest coupling between the disk and the halo. This result is consistent with other studies of halo--disk $T$ correlations in the literature \citep{Valenzuela2024,Keith2025}. 

\textbf{2.} \textbf{Stellar mass dependence:}~One of the main results of this study is that the disk--halo shape correlation depends on the stellar mass of galaxies. The strongest correlation is found for the highest stellar mass bin ($M_\star \geq 10^{10}M_\odot$), with $\rho_s(q) \sim 0.78$ and $\rho_s(T) \sim 0.82$ for the $q$ and $T$ shape parameters, compared with substantially lower values at low masses ($M_\star < 10^{10}M_\odot$). This indicates a threshold-like transition in the dependence of halo shape on stellar mass, i.e., galaxies with $M_\star \geq 10^{10}M_\odot$ occupy different ranges of $s$, $q$ and $T$ than lower mass galaxies. Notably, the minor-to-major axis ratio ($s$) runs opposite to this trend, with $\rho_s(s)$ highest for the low-mass bin ($\rho_s(s)\approx 0.55$) and comparably low for the intermediate- and high-mass bins ($\rho_s(s) \approx 0.41$ and $0.42$, respectively), indicating that while massive galaxies are strongly coupled in triaxial structure, their overall flattening is comparatively decoupled from stellar mass (Section~\ref{subsubsec:Dependence on Stellar Mass}). Although the values of $s_{DM}$ do not change significantly with stellar masses, higher-mass galaxies reach higher peak values of $T_{DM}\, (\sim0.65)$, and $q_{DM}$ shows intermediate changes (Section~\ref{subsubsec:Dependence on Stellar Mass}). For the stellar disk, in contrast, all three shape parameters ($s_{\star}$, $q_{\star}$, and $T_{\star}$) vary significantly. The results in the top row of Figure~(\ref{fig:SQT_combined_3x3}), indicate that the lower-mass galaxies have thicker stellar disks than massive galaxies, but their halos are nearly similar in flattening. The massive-galaxy population thus spans a wider range extending to more triaxial halo configurations, even as its typical (median) halo remains less triaxial than those of lower-mass galaxies. \textbf{These results suggest that stellar disk mass plays an important role in the evolution of the inner halo shapes of galaxies (less in flattening and more in triaxiality).}  

\textbf{3.} \textbf{Gas mass fraction dependence:}
We find that gas-poor galaxies ($f_{\rm gas} < 0.5$) show stronger disk--halo correlations in $q$ ($\rho_s \sim 0.75$) and $T$ ($\rho_s\sim 0.83$) than gas-rich galaxies ($f_{\rm gas} \geq 0.75$), which show very weak correlations ($\rho_s (q) \sim 0.21$, $\rho_s (T) \sim 0.24$). The $s$ correlation, however, is similar across bins ($\rho_s \sim 0.39$ for gas-poor, $\rho_s \sim 0.44$ for moderately gas-rich, and $\rho_s \sim 0.42$ for gas-rich). It is well known that the gas mass fraction of galaxies decreases with increasing stellar mass \citep{catinella.etal.2018}. We also obtain a similar result of strong anti-correlation with our sample shown in Figure~\ref{fig:Hist of stellar mass and gas mass fraction}(c). Consequently, part of the observed dependence on the gas fraction may reflect the underlying stellar-mass dependence. Future work using mass-matched galaxy samples or partial correlation analysis would help isolate the independent contribution of gas fraction to the halo–disk shape coupling. \textbf{Thus, the gas-rich galaxies, which are generally
dwarfs, show weaker triaxial correlation between their stellar disks and DM halos than massive, gas-poor galaxies}. Similar studies were performed by \citet{ das.etal.2020, das.etal.2023} using observations of HI gas velocity dispersion. Although their results depend on the gas disk thickness, they clearly showed that gas-rich (dwarf) and gas-poor galaxies have different halo shapes. 

\textbf{4.} \textbf{Environmental dependence:}~ 
Isolated disk galaxies show a slightly stronger $s$ correlation ($\rho_{\rm s} (s) =0.34$) than disturbed systems ($\rho_{\rm s} (s) =0.23$), whereas disturbed galaxies show stronger $q$ and $T$ correlations ($\rho_{\rm s} (q) =0.55$ and $\rho_{\rm s} (T) =0.60$ versus $\rho_{\rm s} (q) =0.37$ and $\rho_{\rm s} (T) =0.42$). Although the overall disk–halo shape correlations remain broadly similar for isolated and environmentally disturbed galaxies, a weak dependence on environment is observed in the correlation coefficients, suggesting that mergers and tidal interactions may produce secondary modifications to the halo geometry. After separating the merger-affected and tidally disturbed galaxies, we find that neither environment class imprints a distinct signature on the $q$ or $T$ disk--halo shape coupling; the $s$ correlation, however, is significantly weaker for merger-affected galaxies ($\rho_s=0.12$) than for tidally disturbed galaxies ($\rho_s=0.38$), although the merger-only subsample is small ($N=116$). This is shown in Figure~(\ref{fig:Shape correlations for three environmental categories}) in Appendix~\ref{app:Shape correlations for three environmental categories}.  

\textbf{5. Principal axis alignment:}~ Both isolated and disturbed disk galaxies show a strong preference for small minor-axis misalignment angles $\theta_{\rm min}$ confirming that the normal axes of the stellar disk and DM halo are generally co-aligned ($r <r^{\star}_{1/2}$) regardless of environment for most of the galaxies. This is surprising, as interactions and mergers perturb stellar disks, producing tidal tails. The inner halo--disk minor-axis alignment remains largely intact even during interactions, although the disk--halo coupling in overall flattening ($s$) is measurably weaker for merger-affected galaxies specifically (see Appendix~\ref{app:Shape correlations for three environmental categories}). However, it is clear that the low-mass galaxies with $M_\star < 10^{9} M_{\odot}$ have a much wider range of misalignment angles than more massive galaxies ($M_\star \geq 10^{9} M_{\odot}$). This further supports the conclusion that stellar mass plays an important role in the shape correlations between the halo and the disk.  

\textbf{6. Angular momentum alignment:}~
The stellar and DM angular momenta within radius $2\,r^{\star}_{1/2}$ are strongly co-aligned for the full sample, with a median misalignment of only $6.2^\circ$. Disturbed galaxies show a marginally smaller median ($4.7^\circ$) than isolated ones ($6.7^\circ$), indicating that environmental  perturbations do not strongly  disrupt the inner angular momentum alignment. We also find that galaxies with well-aligned angular momenta ($\theta < 5^\circ$) show the strongest triaxiality coupling ($\rho_{\rm s}(T) = 0.52$) but the weakest correlation in $s$ ($\rho_{\rm s}(s) = 0.17$). Galaxies with misaligned angular momenta develop slightly stronger correlations in $s$. The close alignment between the angular momentum vectors and the minor axes of the stellar and dark matter component supports the picture that both components evolve within a common gravitational potential. Better alignment is associated with stronger geometric coupling between the stellar disk and the surrounding halo, consistent with the enhanced shape correlations observed in our analysis. \\

Previous cosmological simulations have shown that both the DM halo and the stellar disk are triaxial in shape \citep{2004IAUS..220..421S, 2021PhRvD.103f3517H,2022ApJ...933..215D} and their morphologies are also correlated. \citet{2019MNRAS.484..476C} showed that the shapes of the DM halo and stellar disk depend on various properties of the galaxy. A study by \citet{Valenzuela2024} presented an analysis similar to ours of the DM halo and stellar disk shapes, but at larger radii ($3\,r^{\star}_{1/2}$) and only for massive ($M_\star \geq 2 \times 10^{10} M_{\odot} $)  disky and non-disky galaxies, using the Magneticum simulation~\citep{2016MNRAS.463.1797D}. They find moderate correlations in $q$ and $T$, and a weak correlation in $s$ -- consistent with our own finding that $s$ is the most weakly coupled parameter even among our high-mass galaxies ($\rho_s(s)=0.42$; Section~\ref{subsubsec:Dependence on Stellar Mass}). However, our analysis (top row in Figure~\ref{fig:SQT_combined_3x3}) shows that there is a strong correlation ($\rho_s\sim 0.82 $) between the triaxiality parameter (T) of the DM halo and that of the stellar disk for massive galaxies with stellar mass ($M_\star \geq 10^{10} M_{\odot}$) at redshift, $z = 0$ within the inner disk ($r < r^{\star}_{1/2}$). The disk minor axes and rotation axes of these galaxies are also closely aligned with the minor axes of their DM halos. In contrast, for less massive galaxies ($M_\star < 10^{10} M_{\odot} $), the disk--halo triaxiality correlation is weaker, especially for dwarfs ($M_\star < 10^{9} M_{\odot} $). The disk and halo minor axes (as well as the disk rotation axes) are also more misaligned for dwarfs. The stronger disk–halo coupling observed in massive galaxies is likely
associated with the deeper gravitational potential wells of these systems. Efficient baryonic condensation redistributes the inner dark matter through gravitational torques and orbital mixing, producing rounder inner halos that more closely follow the stellar mass distribution. In contrast, feedback-driven fluctuations are generally stronger in lower-mass galaxies, producing a more irregular gravitational potential and consequently weaker disk–halo shape correlations.

Figure~(\ref{fig:Spearman rank correlation coefficient with radius}) further shows that the $q$ and $T$ correlations gradually decrease from $\rho_s = 0.78 (q)$ and $0.82(T)$ at $r^{\star}_{1/2}$ to $\rho_{s} = 0.33 (q)$ and $ 0.40(T) $  at $3\, r^{\star}_{1/2} $. The  decline in the shape correlation with increasing radius suggests that the stellar component primarily influences the inner dark matter halo. \new{Since the cumulative EVIM measurement at large radius partly inherits the inner-halo correlation, the actual coupling of the outer halo is weaker than the plotted $\rho_{\rm s}$, which strengthens this conclusion.} Beyond approximately two to three stellar half-mass radii, the halo increasingly preserves its intrinsic triaxial structure established through cosmological assembly and anisotropic accretion, reducing the correspondence between stellar disk and dark matter halo shapes.

Our results are broadly consistent with recent analyses based on the IllustrisTNG \citep[e.g.,][] {2019MNRAS.484..476C}, Magneticum \citep{Valenzuela2024}, and Marvelous/DC Justice League \citep{Keith2025} simulation suites, which have shown that dark matter halos become progressively rounder toward the center owing to baryonic condensation, and their shapes are partly coupled to the baryonic disk, and their minor axes preferentially align with those of the stellar components. Using the same $TNG50$ simulation, \citet{2024ApJ...975..243A} similarly found that DM halo spin is closely coupled to disk-galaxy structure through stellar bar strength, and \citet{2023MNRAS.522.2967A} showed that $TNG50$ halo-spin analogs reproduce the spin and concentration inferred for an observed barred dwarf galaxy, reinforcing the view that the disk--halo connection identified in $TNG50$ extends beyond shape to angular-momentum-based halo properties. Our analysis further shows that this coupling depends strongly on stellar mass and gas fraction, but only weakly on recent environmental disturbances. 

\section{Conclusions} \label{sec:Conclusions}

\textbf{We find a strong correlation ($\mathbf{\rho_s\sim 0.82} $) in the triaxiality parameter ($T$) between the DM halo and the stellar disk for massive galaxies ($\mathbf{M_\star \geq 10^{10} M_{\odot}})$ within the inner disk ($ \mathbf{r\,< r^{\star}_{1/2}}$).} However, the correlation gradually decreases toward the outer disk. Within the inner disk, the disk and halo orientations are also well aligned, particularly for high-mass galaxies. In contrast, the less massive galaxies ($M_\star < 10^{10} M_{\odot}$) show a weaker correlation in triaxiality and their geometric orientations show a looser alignment; dwarfs show an even weaker alignment between the disk and halo shapes. \textbf{Interestingly, the minor-to-major axis ratio ($\mathbf{s}$) runs opposite to this mass trend, with its disk--halo correlation strongest for low-mass galaxies and weakest for massive ones, indicating that stellar mass primarily strengthens the coupling in halo triaxiality ($\mathbf{T}$) and elongation ($\mathbf{q}$) rather than in overall flattening ($\mathbf{s}$). There is also a strong dependence of this disk--halo shape correlation on the gas mass fraction ($\mathbf{f_{\rm gas}}$).} Gas-poor galaxies ($f_{\rm gas} < 0.5$) show strong triaxial coupling, whereas the gas-rich galaxies ($ f_{\rm gas} \geq 0.75 $) show very weak triaxial coupling. This is not surprising, as the stellar mass and the gas mass fraction are strongly anti-correlated. Hence, the dependence on gas fraction may reflect the underlying stellar-mass dependence. We also find that merging events and tidal interactions do not significantly affect the $q$ or $T$ shape correlations of the inner disk, though the $s$ correlation is measurably weaker for merger-affected galaxies specifically (Appendix~\ref{app:Shape correlations for three environmental categories}). \textbf{Thus, our results demonstrate that the disk–halo morphological connection is strongly modulated by stellar mass and gas content, and depends only weakly -- and in a parameter-dependent way -- on environment in the inner disk ($\mathbf{r \sim r^\star_{1/2}}$) of the galaxy.}

The correlation is strongest in massive galaxies, where baryonic condensation dominates the inner gravitational potential, whereas lower-mass systems retain greater influence from feedback-driven fluctuations and cosmological assembly. Future extensions of this work to higher-redshift snapshots and observational comparisons with weak-lensing and stellar-stream constraints will further improve our understanding of galaxy–halo co-evolution. 

%

\begin{acknowledgments}
We thank the anonymous referee for their insightful comments, which have significantly improved the quality and relevance of this paper. We thank Shy Genel for useful feedback on our paper. PH\ thanks and acknowledges the Indian Institute of Astrophysics (IIA) for  financial and infrastructure support. MD\ acknowledges support from the Department of Science and Technology (DST) grant DST/WIDUSHIA/PM/2023/25(G). SA acknowledges support from a UKRI Future Leaders Fellowship (grant no.\ MR/X033740/1). This work used the IllustrisTNG simulations \citep{Springel2018, Pillepich2018, Naiman2018, Marinacci2018, Nelson2018}, publicly available at \url{https://www.tng-project.org} \citep{2019ComAC...6....2N}.  Data were accessed through the illustris\_python library and analyzed using the tng-project.org JupyterLab interface; we thank the TNG team for providing these computational resources. Analysis was performed in the Jupyter interactive environment \citep{Kluyver2016} \del{, using NumPy \citep{Harris2020}, 
SciPy \citep{Virtanen2020}, pandas \citep{McKinney2010}, and Matplotlib \citep{Hunter2007}}.  

\facilities{IllustrisTNG, Jupyter} 

\software{Astropy \citep{2013A&A...558A..33A, 2018AJ....156..123A, 2022ApJ...935..167A},
          NumPy \citep{Harris2020},
          SciPy \citep{Virtanen2020},
          pandas \citep{McKinney2010},
          statsmodels \citep{Seabold2010},
          Matplotlib \citep{Hunter2007}} \\[1pt]

\end{acknowledgments}


\appendix

\balance




\section{\new{Circularity Parameter ($\epsilon$) and Circularity Fraction (\lowercase{$f_{\epsilon}$})}}
\label{app:Definition of Circularity Parameter}

\new{We consider stellar particles within $r_{90}^{\star}$, the radius enclosing $90\%$ of the stellar mass, measured from the potential minimum of each galaxy. After subtracting the center-of-mass velocity, we rotate each galaxy so that its specific stellar angular momentum,
\begin{equation}
\vec{J}_{\rm tot} = \frac{\sum_{i} m_i \, \vec{r}_{i} \times \vec{v}_{i}}{\sum_i m_i},
\end{equation}
points along the positive $z$-axis. We then sort the particles by specific binding energy $E_i$ and, for each stellar particle, define the circularity parameter
\begin{equation}
\epsilon_{i} = \frac{j_{z,i}}{j_{\rm max}(E_{i})},
\end{equation}
where $j_{z,i}$ is its specific angular momentum along $z$, and $j_{\rm max}(E_i)$ is the maximum for a fixed
energy of a particle, which corresponds to a circular orbit. Following \citet{2003ApJ...597...21A}, we classify a galaxy as disk-dominated if the circularity fraction $f_\epsilon$, the fraction of stellar particles with $\epsilon_i > 0.7$, exceeds $40\%$. This yields $1{,}616$ galaxies in $TNG50$, reduced to the final sample of $N=1614$ after the additional cut described in Section~(\ref{sec:TNG50 simulation and Sample selection}).} \\[0.5pt]

\begin{figure*}
    \centering
    \includegraphics[width=1\linewidth]{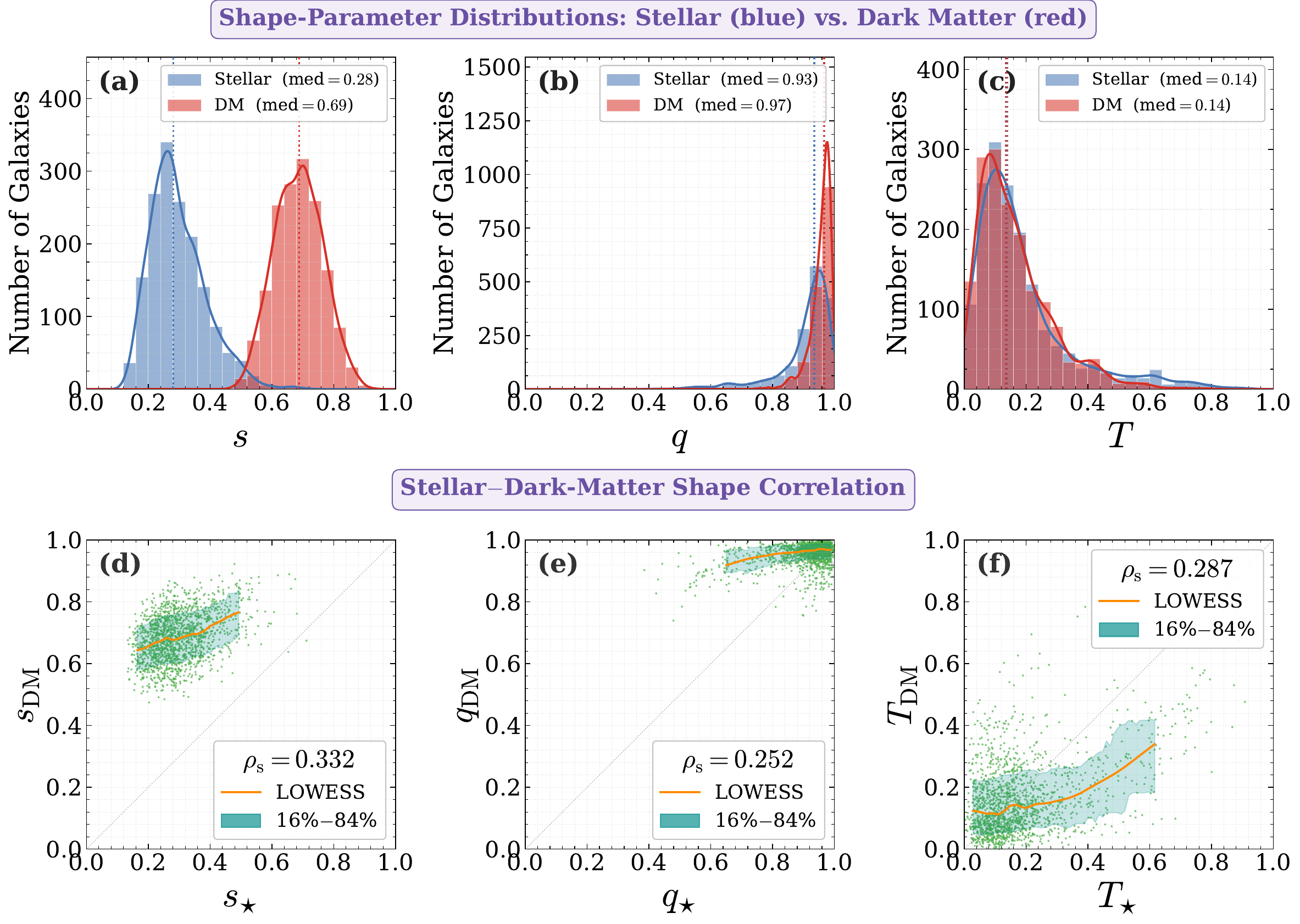}
    \caption{Shape parameter distributions (top row) and disk--halo shape
    correlations (bottom row) for the full disk sample ($N = 1614$) at redshift $z = 0$ within the volume with the radius of $2\,r^{\star}_{1/2}$. This is same as Figure~(\ref{fig:Shape correlations for full disc galaxy sample}), but computed within the radius of $2\,r^{\star}_{1/2}$ instead of $r^{\star}_{1/2}$. \\}
    \label{fig:shape parameters and correaltions at 2R_half}
\end{figure*}

\section{Shape parameter distributions within radius \lowercase{$2\,r^{\star}_{1/2}$}}
\label{app:Shape parameter distributions within radius $2r^{*}_{1/2}$}

Figure~\ref{fig:shape parameters and correaltions at 2R_half}(a)--(c) show the distributions of shape parameters $s$, $q$, and $T$ within $2\,r^{\star}_{1/2}$, and panels (d)-(f) show the corresponding disk–halo correlations between the DM halo and stellar disk. The upper panels show that the distributions of the shape parameters within the radius of $2\,r^{\star}_{1/2}$ differ slightly from those within $r^{\star}_{1/2}$ in Figure~(\ref{fig:Shape correlations for full disc galaxy sample}). The bottom panels show that the correlation strength decreases significantly for both the q and T parameters. However, the $s$ correlation does not show such a significant change in the correlation strength. \\[0.5pt]

\begin{figure*}
    \centering
    \includegraphics[width=1\linewidth]{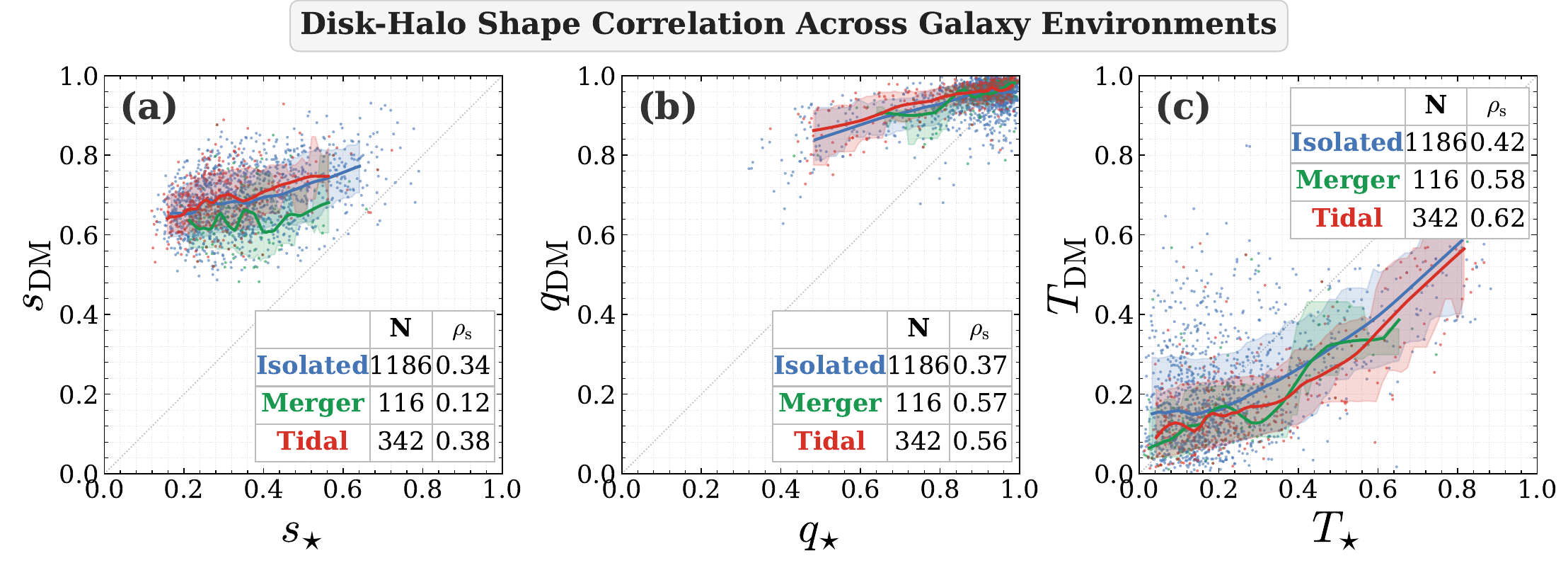}
    \caption{Similar to the shape analysis in Figure~(\ref{fig:Shape correlations for full disc galaxy sample}), with galaxies divided into three dynamical environment categories: isolated (blue, $N = 1186$); merger-affected (green, $N = 116$) and
    tidally disturbed (red, $N = 342$); the latter two subcategories overlap by $30$ galaxies satisfying both criteria. A separate LOWESS median is drawn for each category and the shaded band encloses the 16th--84th percentile range. Merger-affected and tidally disturbed galaxies show no such systematic difference in disk--halo shape correlations compared to isolated disk galaxies. \\[1pt]} 
    \label{fig:Shape correlations for three environmental categories}
\end{figure*}

\section{Shape correlations for three environmental categories}
\label{app:Shape correlations for three environmental categories}

In Figure~(\ref{fig:Shape correlations for three environmental categories}), we show the dependencies of the $s$, $q$, and $T$ correlations on three environmental categories that classify galaxies into three groups based on the environment. These are galaxies that evolved secularly over the last 3 Gyr, galaxies that had strong merger interactions in the past 5 Gyr, and galaxies that experienced strong tidal force from their surroundings in the past 3 Gyr within galactic radius of $2\,r^{\star}_{1/2}$. This is similar to the bottom row of Figure~(\ref{fig:SQT_combined_3x3}). The only change we have made here is that we have divided the disturbed galaxies further into two subcategories based on their types of disturbance, which are merger affects and tidal disturbances along with the isolated category. Note that these two subcategories are not mutually exclusive -- a galaxy that satisfies both the merger-strength and the tidal-strength thresholds (Section~\ref{subsec:Environmental disturbance}) is counted in both. Consequently, $N{\rm merger} + N{\rm tidal} = 116 + 342 = 458$, which exceeds the total disturbed count (428) by 30 -- the number of galaxies classified as both merger-affected and tidally disturbed. We show the shape analysis for these three categories. Figure~(\ref{fig:Shape correlations for three environmental categories}) shows no significant differences in the strength of the correlations for $q$ or $T$ between these two disturbed categories. The $s$ correlation, however, is significantly weaker for merger-affected galaxies ($\rho_s = 0.12$) than for tidally disturbed galaxies ($\rho_s = 0.38$), although the merger-affected subsample is relatively small ($N = 116$). These values are shown in the legends of the respective panels of the plot.  \\[0.5pt]

\section{Justification of $\tau_{\rm cut} = 0.001$.}\label{app:Justification of tau}

Equation~(\ref{eq:tau-def}) is structurally analogous to the AMIGA tidal-strength parameter $Q$ \citep{2007A&A...472..121V}, for which \citet{1984PhR...114..319A} identifies $Q \gtrsim 10^{-2}$ as the onset of measurable external perturbation ($\sim 1\%$ of the target's internal binding force). However, $Q$ is evaluated at the optical isophotal radius $R_p = D_{25}/2$, while $\tau$ uses the disk-interior radius $r_p = 2\,r^\star_{1/2}$; since both scale as $(\text{probe radius})^{3}$, the threshold must be rescaled by $(R_p/r_p)^3$. Using the AMIGA-calibrated relation $R_p = 1.43\,R_{90}$ \citep{2013A&A...560A...9A} and the median concentration index $C = R_{90}/R_{50} = 2.63$ of our disk sample, we obtain $R_p/r_p \simeq 1.43C/2 \simeq 1.88$, i.e.,\ $(R_p/r_p)^3 \simeq 6.65$. Here, $R_{50}$ is $r^\star_{1/2}$ and $R_{90}$ is the radius of the volume within which $90\%$ of stellar particles reside. To bound the uncertainty in the rescaling itself, we adopt a conservative full order-of-magnitude rescaling factor of 10 rather than the empirical value of 6.65. This choice yields a \emph{lower} $\tau_{\rm cut}$ and therefore a marginally more inclusive tidal classification. The resulting threshold is $\tau_{\rm cut} = 10^{-2}/10 = 10^{-3}$, which we adopt as our tidal isolation threshold. \\[0.5pt]



\section*{ORCID iDs}
\noindent
Protap Halder \orcidlink{0009-0000-9770-3957} \href{https://orcid.org/0009-0000-9770-3957}{https://orcid.org/0009-0000-9770-3957}\\
Mousumi Das \orcidlink{0000-0001-8996-6474} \href{https://orcid.org/0000-0001-8996-6474}{https://orcid.org/0000-0001-8996-6474}\\
Sioree Ansar \orcidlink{0000-0002-3353-6421} \href{https://orcid.org/0000-0002-3353-6421}{https://orcid.org/0000-0002-3353-6421}\\
Subinoy Das \orcidlink{0000-0002-7771-180X} \href{https://orcid.org/0000-0002-7771-180X}{https://orcid.org/0000-0002-7771-180X}\\
Razieh Emami\orcidlink{0000-0002-2791-5011}\href{https://orcid.org/0000-0002-2791-5011}{https://orcid.org/0000-0002-2791-5011}\\


\bibliography{sample701}{}
\bibliographystyle{aasjournalv7}

\end{document}